\documentclass[twocolumn]{aastex701}
\usepackage{amsmath}
\usepackage{amssymb}
\usepackage{xspace,xcolor}
\usepackage{natbib}
\usepackage{outlines}
\usepackage{savesym}
\usepackage{booktabs}
\usepackage{footnote}
\usepackage{longtable}
\usepackage{tikz}
\usepackage{multirow}
\usepackage{graphicx}
\usepackage{hyperref}
\usepackage{siunitx}
\usepackage{comment}
\usepackage{float}
\usepackage{braket}
\usepackage{tablefootnote}

\DeclareRobustCommand{\VAN}[3]{#2}
\let\VANthebibliography\thebibliography
\def\thebibliography{\DeclareRobustCommand{\VAN}[3]{##3}\VANthebibliography}

\newcommand{\beq}{\begin{equation}}
\newcommand{\eeq}{\end{equation}}
\definecolor{blazeorange}{rgb}{1.0, 0.4, 0.0}
\definecolor{seagreen}{rgb}{0.18, 0.55, 0.34}
\definecolor{rufous}{rgb}{0.66, 0.11, 0.03}
\definecolor{royalfuchsia}{rgb}{0.79, 0.17, 0.57}
\definecolor{scarlet}{rgb}{1.0, 0.13, 0.0}
\definecolor{royalpurple}{rgb}{0.47, 0.32, 0.66}
\definecolor{darkblue}{rgb}{0, 0, 0.66}

\newcommand{\JHU}{William H. Miller III Department of Physics \& Astronomy, Johns Hopkins University, 3400 N Charles St, Baltimore, MD 21218, USA}
\newcommand{\ARCO}{Astrophysics Research Center of the Open University (ARCO), Department of Natural Sciences, Ra’anana 4353701, Israel}
\newcommand{\GWDC}{Department of Physics, The George Washington University, Washington, DC 20052, USA}

\newcommand{\Caltech}{TAPIR, Mailcode 350-17, California Institute of Technology, Pasadena, CA 91125, USA}
\newcommand{\BurkeCal}{Walter Burke Institute for Theoretical Physics, California Institute of Technology, Pasadena, CA 91125, USA}
\newcommand{\OCIS}{The Observatories of the Carnegie Institution for Science, Pasadena, CA 91101, USA}

\begin{document}

\shorttitle{Galactic $r$-Process Mixing}
\shortauthors{Zenati et al.}

\title{Galactic $r$-Process Mixing with Turbulent Diffusion, Differential Rotation, and Abundance Inhomogeneity}

\correspondingauthor{Yossef Zenati}
\email{yzenati1@jhu.edu}

\author[0000-0002-0632-8897]{Yossef Zenati}
\affiliation{\ARCO}
\affiliation{\JHU}
\email{yzenati1@jhu.edu}

\author[0000-0001-7833-1043]{Paz Beniamini}
\affiliation{\ARCO}
\affiliation{\GWDC}
\email{pazb@openu.ac.il}

\author[0000-0001-6806-0673]{Anthony L.\ Piro}
\affiliation{\OCIS}
\email{piro@carnegiescience.edu}

\author[0000-0002-0491-1210]{Elias R. Most}
\affiliation{\Caltech}
\affiliation{\BurkeCal}
\email{emost@caltech.edu}



\begin{abstract}
The spatial inhomogeneity of Galactic $r$-process material reflects the rarity of enrichment events and how efficiently their ejecta are redistributed through the disk. We study how source discreteness, turbulent diffusion, and differential rotation regulate this inhomogeneity across Galactocentric radius. We distinguish the deformation of individual enrichment regions from the statistical homogenization of a stochastic population. Differential rotation (shear) becomes important for geometrical source overlap when the characteristic overlap time approaches or exceeds the time at which shear appreciably increases the sampled volume, preferentially at low event rates and low turbulent diffusivities. More recent, compact enrichment regions contribute disproportionately to the fluctuations, while the mean abundance accumulates contributions from the entire enrichment history. For a constant injection rate, this leads to a late-time decline of the abundance scatter asymptotically proportional to $t^{-1}$, consistent with our numerical results. The adopted disk-like source distribution introduces a strong radial dependence, with independent enrichment regions overlapping more slowly in the outer disk and abundance fluctuations persisting for longer. Larger event rates and diffusivities reduce the amplitude and persistence of abundance fluctuations, while differential rotation primarily modifies their morphology and fluctuation amplitude. Galactic $r$-process inhomogeneity therefore arises from the interplay between discrete enrichment, turbulent transport, differential rotation, and the Galactocentric environment.
\end{abstract}

\keywords{Galaxy: evolution --- nuclear reactions, nucleosynthesis, abundances --- stars: neutron --- methods: numerical}

\section{Introduction}
\label{sec:introduction}

The origin and Galactic evolution of rapid neutron-capture ($r$-process) elements remain central problems in nuclear astrophysics and Galactic chemical evolution (GCE) \citep[e.g.,][]{Lattimer_Schramm74,CowanJ+21}. Compact-object mergers were identified early as promising sites for producing the heaviest nuclei \citep{Lattimer_Schramm74}, and the multimessenger observations of GW170817 established neutron-star mergers (NSMs) as an astrophysical site of $r$-process nucleosynthesis \citep[see, e.g.,][]{PianElena23}. Whether NSMs account for most of the heavy $r$-process inventory, and whether additional production channels are required, depends not only on the yield of an individual event but also on the event rate, delay-time distribution (DTD), spatial distribution, and subsequent transport of the ejecta through the interstellar medium (ISM) \citep[e.g.,][]{HotokezakaK+15_Nat,Beniamini_Hotokezaka20,DvorkinI+21,HolmbeckE_AndrewsJ24}\footnote{Recent abundance-ratio modeling indicates that a delayed channel consistent with NSMs can account for $\gtrsim95\%$ of Eu production, and plausibly most second- and third-peak material, whereas the first-peak elements require an additional prompt channel with a larger first-to-second peak yield ratio \citep{ZenatiY+26}.}.

Stellar abundances provide direct evidence that $r$-process enrichment is inhomogeneous. Metal-poor stars exhibit a large star-to-star dispersion in heavy $r$-process abundances, whereas the scatter decreases toward higher metallicity \citep{FrebelA_NorrisJ11, CowanJ+21}. Europium (Eu), whose abundance is dominated by the $r$-process, is particularly useful for tracing this evolution. Ultra-faint dwarf galaxies provide a striking example. Reticulum~II hosts several strongly $r$-process-enhanced stars with $[\rm{Eu}/\rm{H}]\approx-1$ \citep{JiA+16_RetII, Roederer2016}, while comparable systems show substantially lower Eu abundances or only upper limits \citep{Frebel2010, Frebel2014, Roederer2014}. This contrast is consistent with enrichment by a small number of rare events, potentially a single dominant event in Reticulum~II, and provides constraints on the event rate and yield per event \citep{BHP2016a}. More generally, the declining abundance scatter toward higher metallicity is consistent with the increasing contribution and spatial overlap of independent enrichment histories. Radioactive-isotope abundances provide a complementary constraint, likewise supporting a picture in which the heavy $r$-process is associated with relatively rare, high-yield events \citep{HotokezakaK+15_Nat}.

Spatially resolved abundance measurements provide an additional constraint on Galactic transport. Large-scale chemical structure is observed across the Milky Way (MW) disk and halo \citep{IvezicZ+08, ChandraV+26}. For neutron-capture elements, \citet{MoleroM+23} find a present-day open-cluster $[\rm{Eu}/\rm{H}]$ gradient of $\simeq-0.017~{\rm dex\,kpc^{-1}}$, while their fiducial model with radially varying star-formation efficiency predicts $\simeq-0.051~{\rm dex\,kpc^{-1}}$. At smaller spatial scales, \citet{RitcheyA+23} find a metallicity dispersion of only $\sim 0.10$ dex among neutral-ISM sight lines in the Solar neighborhood, consistent with efficient local chemical mixing. These measurements probe complementary aspects of Galactic transport, with radial abundance gradients tracing large-scale redistribution and local abundance scatter constraining the efficiency of chemical homogenization.

Traditional one-zone GCE models have been highly successful in connecting nucleosynthetic sources, stellar lifetimes, DTDs, and gas evolution to mean abundance trends \citep{Matteucci2014,CoteB+18,MisheninaT+22,KobayashiC+23}. By construction, however, one-zone calculations average over the spatial structure produced by discrete enrichment events. This distinction is especially important for rare sources such as NSMs, for which the location and time since each enrichment event can remain important long after the material is injected into the ISM. Gravitational-wave population analyses likewise indicate that NSMs are intrinsically rare \citep{LIGO+23_Rates}. Such rates are broadly compatible, within the substantial uncertainties in ejecta yields and Galactic retention, with the event rates required to account for the heavy $r$-process inventory \citep{Hotokezaka+18}.

A complementary line of theoretical work has therefore examined the spatial transport and stochastic mixing of metals. \citet{PetitA+15} showed that differential rotation can wind non-axisymmetric abundance structure to smaller spatial scales, where turbulent transport can erase it more efficiently. \citet{KrumholzM_TingYuan_Sen18} developed a stochastic injection--diffusion framework that connects discrete enrichment events to the variance and spatial correlations of Galactic abundance fields. For the $r$-process specifically, \citet{BeniaminiP_Dovrkin_Silk18} studied the retention of rare enrichment events in dwarf galaxies, while \citet{Beniamini_Hotokezaka20} developed an analytic and Monte Carlo model for turbulent redistribution of $r$-process material in the MW. They showed that the abundance scatter depends jointly on the event rate and turbulent diffusivity, with characteristic source-overlap times of order $100$--$200~{\rm Myr}$ over their allowed parameter space. \citet{DvorkinI+21} subsequently incorporated turbulent dispersal of NSM ejecta into a semi-analytic GCE framework and showed that incomplete mixing can account for much of the observed $[\rm{Eu}/\rm{Fe}]$ scatter, particularly at low metallicity. Recent star-by-star high-resolution simulations that explicitly include NSMs have further demonstrated that the nucleosynthetic source channel leaves measurable signatures in the spatial and temporal abundance structure of both the ISM and newly formed stars \citep{ZhangC+25}.

Turbulent diffusion and differential rotation act in physically different ways. Diffusion gradually increases the spatial extent of the ejecta and therefore the volume over which independently enriched regions can overlap \citep{YangC_KrumholzM12, KrumholzM_TingYuan_Sen18, Beniamini_Hotokezaka20}. Differential rotation modifies this rate of expansion in the azimuthal direction due to the radial variation of the orbital frequency \citep{YangC_KrumholzM12, PetitA+15}. Shear can therefore strongly modify the morphology of an individual enrichment region. The loss of spatial identity of a single event is not equivalent to chemical homogenization of a stochastic population, which depends on both the overlap of independent enrichment histories and their relative contributions to the local abundance.

This distinction is also intrinsically radius-dependent. For a disk-like source distribution, the local density of enrichment events decreases with Galactocentric radius, while the orbital frequency and shear rate vary systematically across the disk \citep{ChiappiniC+97, EilersA+19}. The same turbulent diffusivity can therefore correspond to substantially different source-overlap conditions in the inner and outer Galaxy. The inner disk samples more independent enrichment histories and is expected to approach chemical homogeneity more rapidly, whereas the outer disk can retain substantial abundance fluctuations for longer \citep{Beniamini_Hotokezaka20,DvorkinI+21}. Spatial coverage and chemical homogeneity are likewise distinct, since enriched material can become widespread while retaining significant local abundance fluctuations \citep{YangC_KrumholzM12, KrumholzM_TingYuan_Sen18}.

In this work, we isolate these effects by first characterizing the transport of an individual enrichment event and then constructing stochastic Galactic populations of discrete sources. We use this framework to determine how rapidly spatial abundance inhomogeneities are suppressed, when differential rotation significantly modifies source overlap relative to turbulent diffusion and event rate, and whether substantial abundance fluctuations can persist after $r$-process material has become spatially widespread. We then determine how these effects vary with Galactocentric radius.

The paper is organized as follows. In Section~\ref{sec:model}, we introduce the physical transport model, starting with the evolution of a single enrichment event and extending it to a stochastic population, along with the relevant transport and source-overlap timescales. In Section~\ref{sec:results}, we present the resulting spatial and temporal abundance structure and quantify the effects of turbulent diffusion, differential rotation, event rate, and Galactocentric radius. In Section~\ref{sec:discussion_conclusions}, we discuss the model's physical implications and limitations and summarize the main findings.

\section{Transport Physics Model}
\label{sec:model}

We model the freshly synthesized $r$-process material as a passive tracer with density $\rho_r$ transported through the turbulent ISM \citep{deAvillezM_MacLowM02,YangC_KrumholzM12,KrumholzM_TingYuan_Sen18,Beniamini_Hotokezaka20,KolborgN+22}. In an inertial frame its transport is described by

\begin{equation}
\frac{\partial \rho_r}{\partial t}
+\boldsymbol{v}\cdot\nabla\rho_r = D\nabla^2\rho_r-\frac{\rho_r}{\tau}+\mathcal{S}_r,
\label{eq:transport_global}
\end{equation}
where $D$ is the isotropic turbulent diffusivity, $\mathcal{S}_r$ is the source term, and $\tau$ denotes a possible radioactive lifetime. The tracer considered here is Eu, which is stable on the timescales of interest, so we take $\tau\rightarrow\infty$.

For an event occurring at radius $R_i$, we introduce a local frame corotating at $\Omega_i=\Omega(R_i)$, with $x=R-R_i$ and local azimuthal coordinate $y$. Expanding the rotation field to first order in $x/R_i$ gives
\begin{equation}
\frac{\partial \rho_r}{\partial t}
-q_i\Omega_i x\frac{\partial\rho_r}{\partial y} = D\nabla^2\rho_r+\mathcal{S}_r,
\label{eq:transport_local}
\end{equation}
After neglecting mean radial and vertical bulk flows, $v_R=v_z=0$. The local shear quantities are
\begin{equation}
q_i\equiv
-\left.\frac{d\ln\Omega}{d\ln R}\right|_{R_i},
\qquad
s_i = q_i\Omega_i.
\label{eq:q_def}
\end{equation}

We adopt $\Omega_i = v_0/R_i$, with $v_0 = 225~{\rm pc\, Myr^{-1}}$, as a convenient normalization consistent with the approximately flat Galactic rotation curve \citep[see,][]{Bland-HawthornJ_GerhardO16, EilersA+19}, and use $q = 1.15$ as our fiducial local logarithmic slope. The pair $(\Omega_i,q)$ should therefore be understood as a local shearing-sheet prescription rather than as a single exact global rotation curve. A no-shear control adopts $q = 0$.

\subsection{Single-event transport}
\label{subsec:single_event}

Before constructing a Galactic population, we consider one enrichment event. We initialize the ejecta as a three-dimensional Gaussian of width $\sigma_0$. For an explosive source such as a NSM or supernova, $\sigma_0$ represents the unresolved early phase in which freshly synthesized material is carried outward by a fast blast wave before slowing to velocities of order the local ISM sound speed, after which turbulent mixing becomes effective \citep{HotokezakaK+15_Nat,KrumholzM_TingYuan_Sen18,BeniaminiP_Dovrkin_Silk18}. We adopt $\sigma_0 = 50$, $75$, $\& 150~{\rm pc}$ in the calculations. At the epochs emphasized below, the subsequent diffusive growth dominates over this initial scale. With constant $D$ and local linear shear, the distribution remains Gaussian but develops an anisotropic covariance tensor. Its radial and vertical widths are
\begin{equation}
\sigma_R^2 = \sigma_z^2 = \sigma_0^2+2D\Delta t,
\label{eq:sigmaR}
\end{equation}
whereas the azimuthal covariance contains the shear-enhanced term
\begin{equation}
C_{yy} = \sigma_0^2+2D\Delta t +s_i^2\left(\sigma_0^2\Delta t^2+\frac{2}{3}D\Delta t^3\right).
\label{eq:Cyy_main}
\end{equation}
Thus, once the initial width becomes unimportant, $\sigma_R$ and $\sigma_z$ grow as $t^{1/2}$, while in the shear-dominated limit $\sigma_y = C_{yy}^{1/2}\propto t^{3/2}$. The complete covariance matrix and periodically wrapped Green's function are given in Appendix~\ref{app:single_event_kernel}.

\subsection{Source-transport scales \& analytic modeling}
\label{subsec:timescales}

Several timescales describe physically distinct aspects of the transport. The shear-strain time\footnote{The time for differential rotation to produce an order-unity shear deformation.} is
\begin{equation}
t_{\rm sh} = (q\Omega_i)^{-1}.
\label{eq:tsh}
\end{equation}

A separate single-event quantity is the azimuthal wrapping time, defined as the time required for the rms shear-enhanced azimuthal displacement to reach a value comparable to one Galactic circumference. Using $\langle\Delta y^2\rangle_{\rm sh}\simeq(2/3)(q\Omega_i)^2Dt^3$ and setting this equal to $(2\pi R_i)^2$ gives
\begin{equation}
t_{\rm wrap}
= \left[\frac{6\pi^2R_i^4}{Dq^2v_0^2} \right]^{1/3}.
\label{eq:twrap}
\end{equation}
Using the fiducial values,
\begin{equation}
\begin{split}
t_{\rm wrap}\simeq{}&
1.54~{\rm Gyr}
\left(\frac{R_i}{8~{\rm kpc}}\right)^{4/3}
\left(\frac{D}{1~{\rm kpc^2\,Gyr^{-1}}}\right)^{-1/3}\\
&\times
\left(\frac{q}{1.15}\right)^{-2/3}
\left(\frac{v_0}{225~{\rm pc\,Myr^{-1}}}\right)^{-2/3}.
\end{split}
\label{eq:twrapScaled}
\end{equation}
Equivalently,
\begin{equation}
t_{\rm wrap} = \left(\frac{3}{2}t_{\rm diff}t_{\rm sh}^2\right)^{1/3},
\label{eq:twrap_hierarchy}
\end{equation}
where $t_{\rm diff}\equiv (2\pi R_i)^2/D$ is the diffusion time across a length $2\pi R_i$. At $R_i=8~{\rm kpc}$, $q=1.15$, and $v_0=225~{\rm pc\,Myr^{-1}}$, we obtain $t_{\rm sh}\simeq31~{\rm Myr}$ and $t_{\rm wrap}\simeq 1.54~{\rm Gyr}$ for $D=1~{\rm kpc^2\,Gyr^{-1}}$; for $D= 0.1~{\rm kpc^2\,Gyr^{-1}}$, $t_{\rm wrap}\simeq 3.31~{\rm Gyr}$. These values illustrate the hierarchy $t_{\rm sh}\ll t_{\rm wrap}\ll t_{\rm diff}$. 
The Fourier amplitudes used in Appendix~\ref{app:single_event_mixing} provide a continuous diagnostic of periodic azimuthal structure, but we do not identify a chosen Fourier threshold with the physical population mixing time. Instead, the overlap of independent enrichment events provides a characteristic scale for the onset of population mixing, which we distinguish from the subsequent suppression of abundance fluctuations.

\begin{figure*}
\centering
\includegraphics[width=0.99\textwidth]{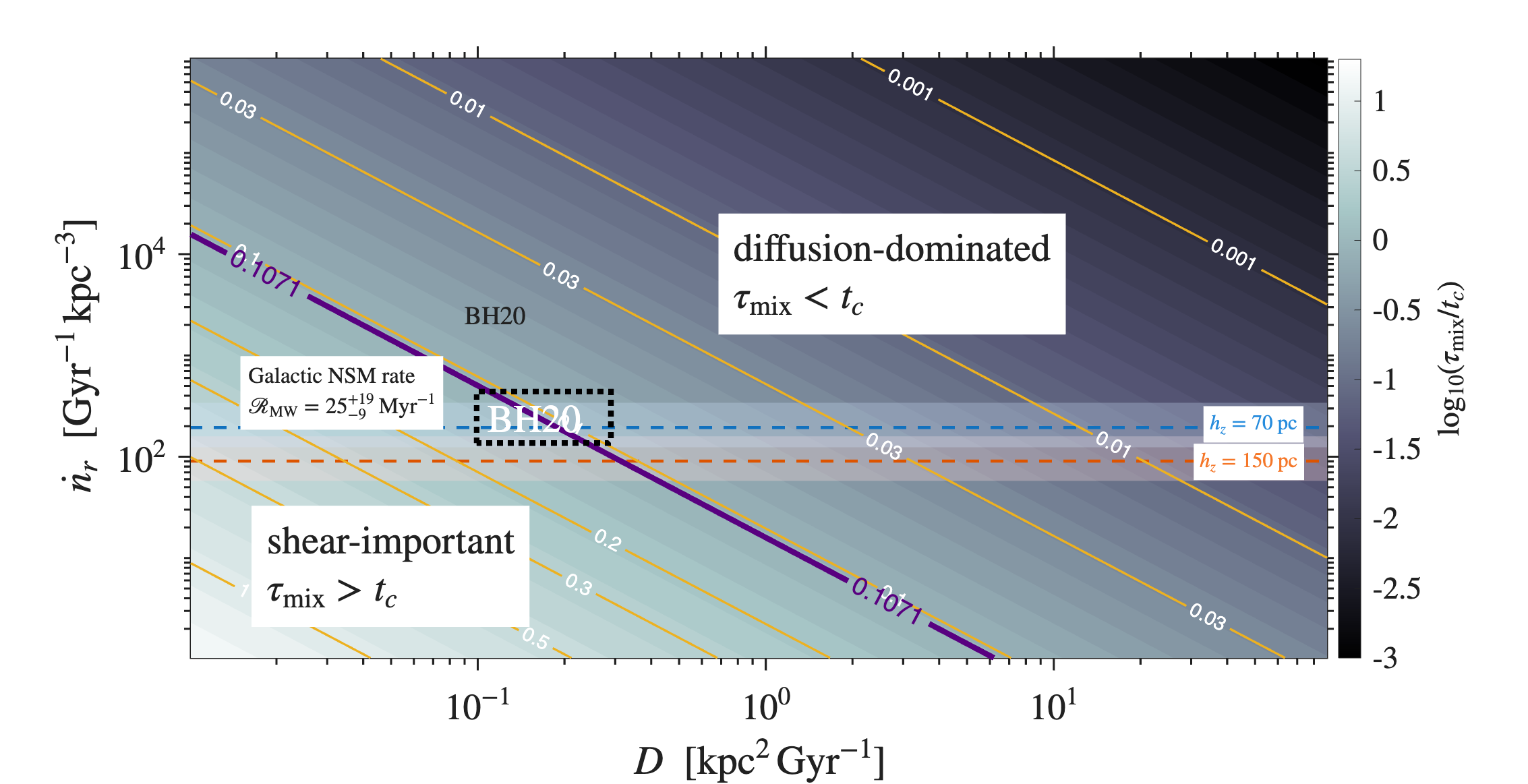}
\caption{Regimes of source overlap in the diffusion coefficient--event-rate plane at $R=8~{\rm kpc}$. The color scale shows $\log_{10}(\tau_{\rm mix}/t_c)$, where $\tau_{\rm mix}$ is obtained by numerically solving $\dot n_r\tau_{\rm mix}V(\tau_{\rm mix}) = 1$ using the full swept volume in Equation~(\ref{eq:swept_volume}), and $t_c=\sqrt{12}/(q\Omega_i)\simeq107~{\rm Myr}$ marks the time at which the shear contribution to the swept volume becomes comparable to the diffusion term. Orange contours show $\tau_{\rm mix}$ in Gyr, while the thick purple contour denotes $\tau_{\rm mix} =t_c$. For $\tau_{\rm mix}>t_c$, primarily at low $D$ and low event rates, differential rotation significantly stretches an enrichment region before independent events overlap. For $\tau_{\rm mix}<t_c$, source overlap occurs before shear becomes important and the mixing is diffusion-controlled. The horizontal shaded bands show the local volumetric rates at $R=8~{\rm kpc}$ corresponding to a Galactic neutron-star merger rate $\mathcal{R}_{\rm MW}=25^{+19}_{-9}~{\rm Myr^{-1}}$ for $h_z=70$ and $150~{\rm pc}$, with dashed lines marking the central values. For the adopted Galactic parameters, the transition follows Equation~(\ref{eq:ncrit}). The black-dot box shows the regime of D and rates from \cite{Beniamini_Hotokezaka20}, where they studied a diffusion-only model.}
\label{fig:Map_ndot_D}
\end{figure*}
Excluding the initial kernel width, we estimate each enrichment region’s effective sampled volume from the three-dimensional Gaussian covariance,
\begin{equation}
V(t)\simeq
\frac{4\pi}{3}(2Dt)^{3/2}
\left[
1+\frac{(q\Omega_i t)^2}{12}
\right]^{1/2}.
\label{eq:swept_volume}
\end{equation}

We define the source-overlap time by $\dot n_r\,\tau_{\rm mix}\,V(\tau_{\rm mix})\simeq 1$, where $\dot n_r$ is the local volumetric event rate.

In the diffusion-dominated limit, $q\Omega_i\tau_{\rm mix}\ll\sqrt{12}$, Equation~(\ref{eq:swept_volume}) reduces to $V\propto(Dt)^{3/2}$ and gives

\begin{equation}
\tau_{\rm mix,0} = \left(\frac{3}{8\sqrt{2}\pi}\right)^{2/5}\dot n_r^{-2/5}D^{-3/5}.
\label{eq:taumix_scaling}
\end{equation}
The scaling $\tau_{\rm mix,0}\propto\dot n_r^{-2/5}D^{-3/5}$ is the familiar diffusion-limit result \citep{Beniamini_Hotokezaka20}. For the adopted exponential source profile, $\dot n_r\propto\exp(-R/R_d)$ to leading order, and therefore

\begin{equation}
\tau_{\rm mix,0}(R)
\propto
\exp\left(\frac{2R}{5R_d}\right)D^{-3/5},
\label{eq:taumix_radius}
\end{equation}

implying an increase by a factor $\simeq 2.9$ between $R = 5$ and $12~{\rm kpc}$ for $R_d = 2.6~{\rm kpc}$.

Equation~(\ref{eq:swept_volume}) also shows that shear becomes important for source overlap only when the overlap time is comparable to or longer than

\begin{equation}
t_c = \frac{\sqrt{12}}{q\Omega_i}=\sqrt{12}t_{\rm sh}.
\label{eq:tc}
\end{equation}
When $\tau_{\rm mix,0}\ll t_c$, independent enrichment regions overlap before shear substantially modifies the swept volume. When $\tau_{\rm mix,0}\gg t_c$, shear becomes important before diffusion alone would establish source overlap. We therefore keep the single-event wrapping time and the population source-overlap time conceptually distinct.

In the asymptotic shear-enhanced regime, $t_c\ll\tau_{\rm mix,0}$, the shear term dominates the swept volume. The corresponding overlap time satisfies
\begin{equation}
\begin{split}
\tau_{\rm mix,sh}
&\simeq
t_c^{2/7}\tau_{\rm mix,0}^{5/7}\\
&\simeq
\left(\frac{3\sqrt{3}}{4\pi\sqrt{2}}\right)^{2/7}
\dot n_r^{-2/7}
D^{-3/7}
(q\Omega_i)^{-2/7}.
\end{split}
\label{eq:taumix_shear}
\end{equation}

The numerical prefactor in the second line is approximately $0.704$. Defining the crossover by the full condition $\tau_{\rm mix} = t_c$ gives
\begin{equation}
\begin{split}
\dot n_{r,\rm crit}
&=
\frac{3}{16\pi D^{3/2}t_c^{5/2}}\\
&\simeq
15.9~{\rm Gyr^{-1}\,kpc^{-3}}
\left(\frac{D}{1~{\rm kpc^2\,Gyr^{-1}}}\right)^{-3/2}
\left(\frac{R}{8~{\rm kpc}}\right)^{-5/2}\\
&\qquad\times
\left(\frac{q}{1.15}\right)^{5/2}
\left(\frac{v_0}{225~{\rm pc\,Myr^{-1}}}\right)^{5/2}.
\end{split}
\label{eq:ncrit}
\end{equation}

This crossover separates shear-important source overlap from the diffusion-dominated regime and motivates the parameter-space comparisons below. The above criterion is derived in the locally homogeneous, three-dimensional limit. Its quantitative applicability becomes increasingly restricted once the vertical extent of an enrichment region exceeds the characteristic source-layer thickness. In this limit, the overlap of enrichment regions depends on the projected area and surface event rate rather than on the three-dimensional swept volume and midplane event rate alone. 

For comparison with the stochastic calculations, the adopted spatial source distribution gives
\begin{equation}
\begin{split}
\dot n_r(R,0) ={}&
\frac{N_{\rm event}/T_{\rm end}}
{4\pi h_z\int_{R_{\min}}^{R_{\max}}R'e^{-R'/R_d}\,dR'}
e^{-R/R_d}\\
\simeq{}&
27.6
\left(\frac{N_{\rm event}}{8\times10^3}\right)
\left(\frac{T_{\rm end}}{2~{\rm Gyr}}\right)^{-1}
\left(\frac{h_z}{150~{\rm pc}}\right)^{-1}\\
&\times
\exp\left[-\frac{R-8~{\rm kpc}}{2.6~{\rm kpc}}\right]
{\rm Gyr^{-1}\,kpc^{-3}}.
\end{split}
\label{eq:local_event_rate}
\end{equation}

Here the vertical source distribution is normalized as $p(z)=\exp(-|z|/h_z)/(2h_z)$. Thus, the $N_{\rm event} = 8\times 10^3$ and $8\times 10^4$ populations correspond to local rates of approximately $28$ and $280~{\rm Gyr^{-1}\,kpc^{-3}}$, respectively, at $R = 8~{\rm kpc}$ for $h_z = 150~{\rm pc}$.

For orientation, we also compare with the recent Galactic NSM estimate $\mathcal{R}_{\rm MW} = 25^{+19}_{-9}~{\rm Myr^{-1}}$ \citep{ColomiBernadichM+23}. Extrapolating the same exponential radial profile over the full disk gives
\begin{equation}
\dot n_{r,\rm MW}(R,0) = \frac{\mathcal{R}_{\rm MW}}
{4\pi h_zR_d^2}
e^{-R/R_d}.
\label{eq:MW_local_rate}
\end{equation}

At $R = 8~{\rm kpc}$, this corresponds to approximately $58$--$159~{\rm Gyr^{-1}\,kpc^{-3}}$ for $h_z=150~{\rm pc}$ and $124$--$341~{\rm Gyr^{-1}\,kpc^{-3}}$ for $h_z=70~{\rm pc}$, with central values of approximately $90$ and $194~{\rm Gyr^{-1}\,kpc^{-3}}$. Figure~\ref{fig:Map_ndot_D} shows these ranges. For NSM-like Galactic rates, whether differential rotation affects population mixing therefore depends sensitively on the turbulent diffusivity. Values of $D$ inferred from $r$-process abundance scatters \citep{Beniamini_Hotokezaka20} correspond to values near the transition line between the shear- and diffusion-dominated regimes.

Figure~\ref{fig:Map_ndot_D} summarizes the analytic source-overlap regimes at $R=8~{\rm kpc}$. The color scale shows $\log_{10}(\tau_{\rm mix}/t_c)$, obtained by solving the full overlap condition using Equation~(\ref{eq:swept_volume}). The thick contour marks $\tau_{\rm mix}=t_c$, separating shear-important overlap from the diffusion-dominated regime. The stochastic calculations in Section~\ref{sec:results} examine how these characteristic overlap conditions relate to the evolution of abundance fluctuations. Nevertheless, it is therefore interpreted as a locally homogeneous, three-dimensional reference for the relative importance of shear and diffusion in establishing source overlap.

\subsection{Stochastic enrichment population}
\label{subsec:events}

Each enrichment event is specified by its occurrence time, birth position, and tracer yield. Event times are sampled uniformly over $0<T_i<T_{\rm end}$, corresponding to a constant mean rate over the controlled $2~{\rm Gyr}$ interval. This should not be confused with the NSM DTD, which relates binary formation to merger. We adopt a constant rate here to isolate the transport physics over the relatively short modeled interval \citep{Beniamini_Hotokezaka20}.
The radial source distribution is assumed to follow
\begin{equation}
p(R)\,dR \propto R\exp(-R/R_d)\,dR,
\qquad
4\leq R/{\rm kpc}\leq15,
\label{eq:radial_pdf}
\end{equation}

The factor $R$ accounts for the cylindrical area element, so that the underlying source surface density follows an exponential disk, $\Sigma_{\rm src}(R)\propto e^{-R/R_d}$. The adopted $4$--$15~{\rm kpc}$ interval is a modeling domain rather than a physical \textit{cutoff} in star formation. In particular, the inner boundary avoids the central Galaxy, where the bar/bulge structure and departures from axisymmetry make the local shearing-sheet approximation less appropriate \citep{Bland-HawthornJ_GerhardO16, EilersA+19}. Each event retains its continuous birth radius $R_i$, and we evaluate the local quantities $\Omega_i = v_0/R_i$ and $s_i = q\Omega_i$ at that radius.

The $N_{\rm event} = 8\times 10^3$ and $8\times 10^4$ calculations correspond to mean source rates of $4$ and $40~{\rm Myr^{-1}}$, respectively, within the modeled $4$--$15~{\rm kpc}$ source region. We restrict the source population to this region to define a controlled Galactic-disk domain spanning the radii analyzed below while avoiding stronger limitations of the local shearing-sheet approximation toward the inner Galaxy. The catalog generator uses a fixed tracer yield per event, so increasing $N_{\rm event}$ changes both the event rate and the total tracer mass injected over $2~{\rm Gyr}$. This does not affect the normalized scatter diagnostic because a common multiplicative rescaling of all event yields cancels in $\Sigma_r/\langle\Sigma_r\rangle_\phi$. The comparison therefore isolates how source granularity changes the local overlap of independent enrichment histories, while the absolute Eu production normalization remains outside the scope of the present transport calculation.\footnote{For orientation only, extrapolating the same exponential profile over the full disk would place approximately $52\%$ of the events in the modeled $4$--$15~{\rm kpc}$ interval, corresponding to model-dependent total rates of roughly $7.6$ and $76~{\rm Myr^{-1}}$. These extrapolated rates are not used in the stochastic calculations.}

The total tracer density is the linear superposition of all events that have occurred by time $t$. The corresponding active tracer mass is $M_{\rm active}(t) = \sum_{T_i\leq t}M_{r,i}$, and surface-density fields $\Sigma_r(R,\phi,t)$ are stored every $25~{\rm Myr}$. To quantify the spatial inhomogeneity, we define the azimuthal mean surface density at fixed radius and time,
\begin{equation}
\langle\Sigma_r(R,t)\rangle_\phi = \frac{1}{2\pi}\int_0^{2\pi}\Sigma_r(R,\phi,t)\,d\phi,
\label{eq:mean_sigma}
\end{equation}
and characterize local abundance fluctuations by
\begin{equation}
\delta_r(R,\phi,t) = \log_{10}\left[\frac{\Sigma_r(R,\phi,t)}
{\langle\Sigma_r(R,t)\rangle_\phi}\right].
\label{eq:delta_r}
\end{equation}

We quantify the azimuthal logarithmic scatter of the projected
tracer field as
\begin{equation}
\sigma_{\rm dex}(R,t) = \frac{P_{84}(\delta_r)-P_{16}(\delta_r)}{2},
\end{equation}

where $P_{16}$ and $P_{84}$ are the 16th and 84th percentiles of $\delta_r$ over the selected azimuthal cells, $0\leq\phi<2\pi$, at fixed $(R,t)$. Thus, $R$ is held fixed, and the vertical direction has already been integrated into $\Sigma_r$. The quantity $\sigma_{\rm dex}$ measures azimuthal abundance scatter and should not be confused with the three-dimensional kernel widths $\sigma_R$, $\sigma_y$, and $\sigma_z$. We evaluate the logarithmic statistic for $\Sigma_r>10^{-6}\langle\Sigma_r\rangle_\phi$, and we require at least 16 selected azimuthal cells to evaluate $\sigma_{\rm dex}$. We retain the excluded fraction separately rather than replacing weakly enriched cells with an arbitrary density floor.

Table~\ref {tab:parameters} summarizes the transport and source parameters used in the main calculations. The additional $N_{\rm event} = 500$ and $2000$ calculations used in Section~\ref{subsec:overlap_results} are low-rate diagnostic runs designed specifically to expose the shear dependence.

\begin{deluxetable}{lll}
\tablecaption{Transport and source parameters adopted in the calculations.\label{tab:parameters}}
\tablehead{
\colhead{Quantity} & \colhead{Value} & \colhead{Description}
}
\startdata
$D$ & $0.1,\ 1.0~{\rm kpc^2\,Gyr^{-1}}$ & Turbulent diffusivity \\
$q$ & $0,\ 1.15$ & Local shear parameter \\
$v_0$ & $225~{\rm pc\,Myr^{-1}}$ & Circular-speed normalization \\
$\sigma_0$ & $50,\ 75,\ 150~{\rm pc}$ & Initial cloud width \\
$T_{\rm end}$ & $2~{\rm Gyr}$ & Evolution interval \\
$N_{\rm event}$ & $8\times 10^3,\ 8\times10^4$ & Main population event numbers \\
$\mathcal{R}_{4-15}$ & $4,\ 40~{\rm Myr^{-1}}$ & Mean event rate in $4$--$15~{\rm kpc}$ \\
$R_i$ & $4$--$15~{\rm kpc}$ & Event birth-radius range \\
$R_d$ & $2.6~{\rm kpc}$ & Source radial scale length \\
$h_z$ & $50$--$150~{\rm pc}$ & Source vertical scale height \\
$\Delta t_{\rm out}$ & $25~{\rm Myr}$ & Interval between stored surface-density outputs \\
\enddata
\end{deluxetable}

\begin{figure*}
\centering
\includegraphics[width=0.49\textwidth]{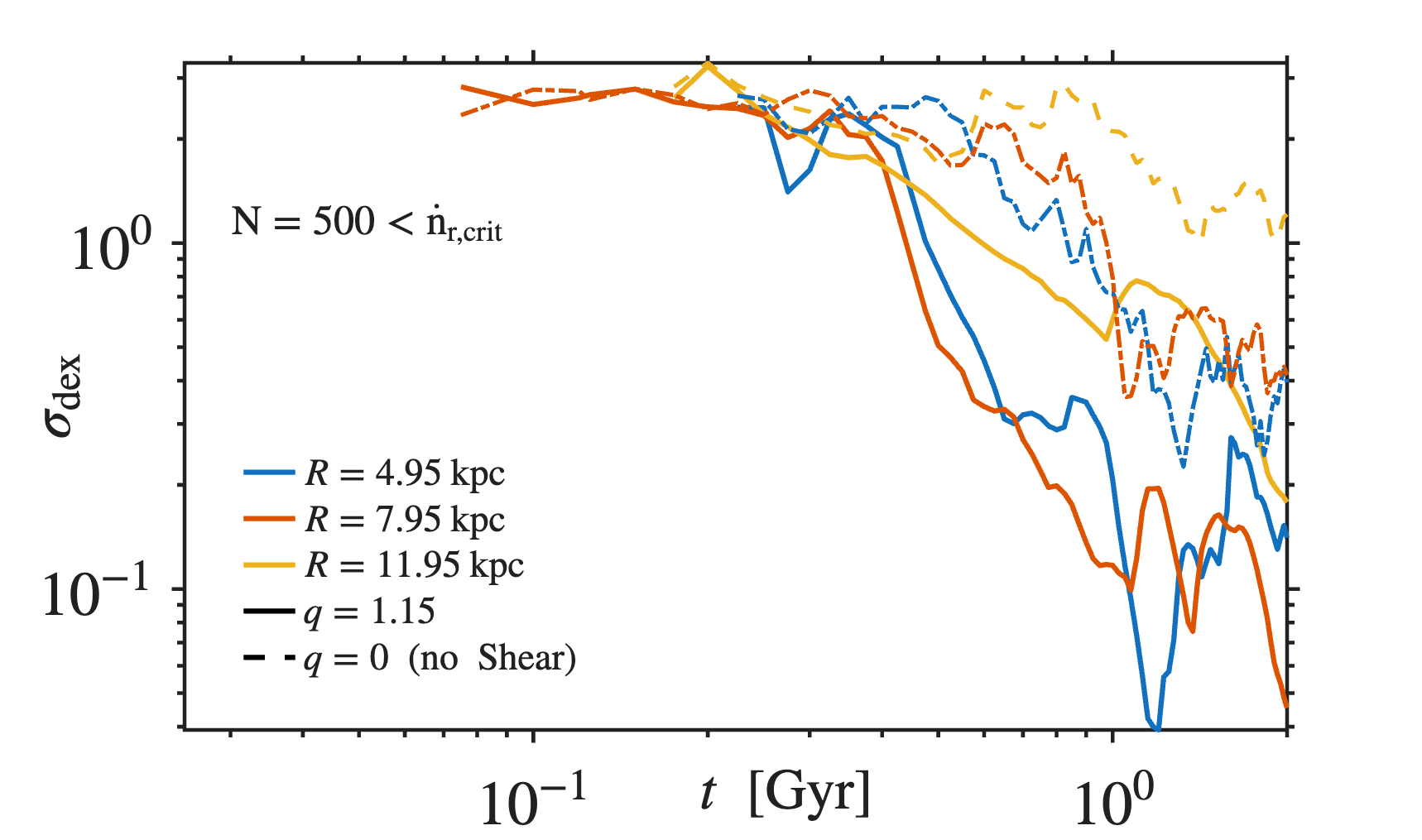}
\includegraphics[width=0.49\textwidth]{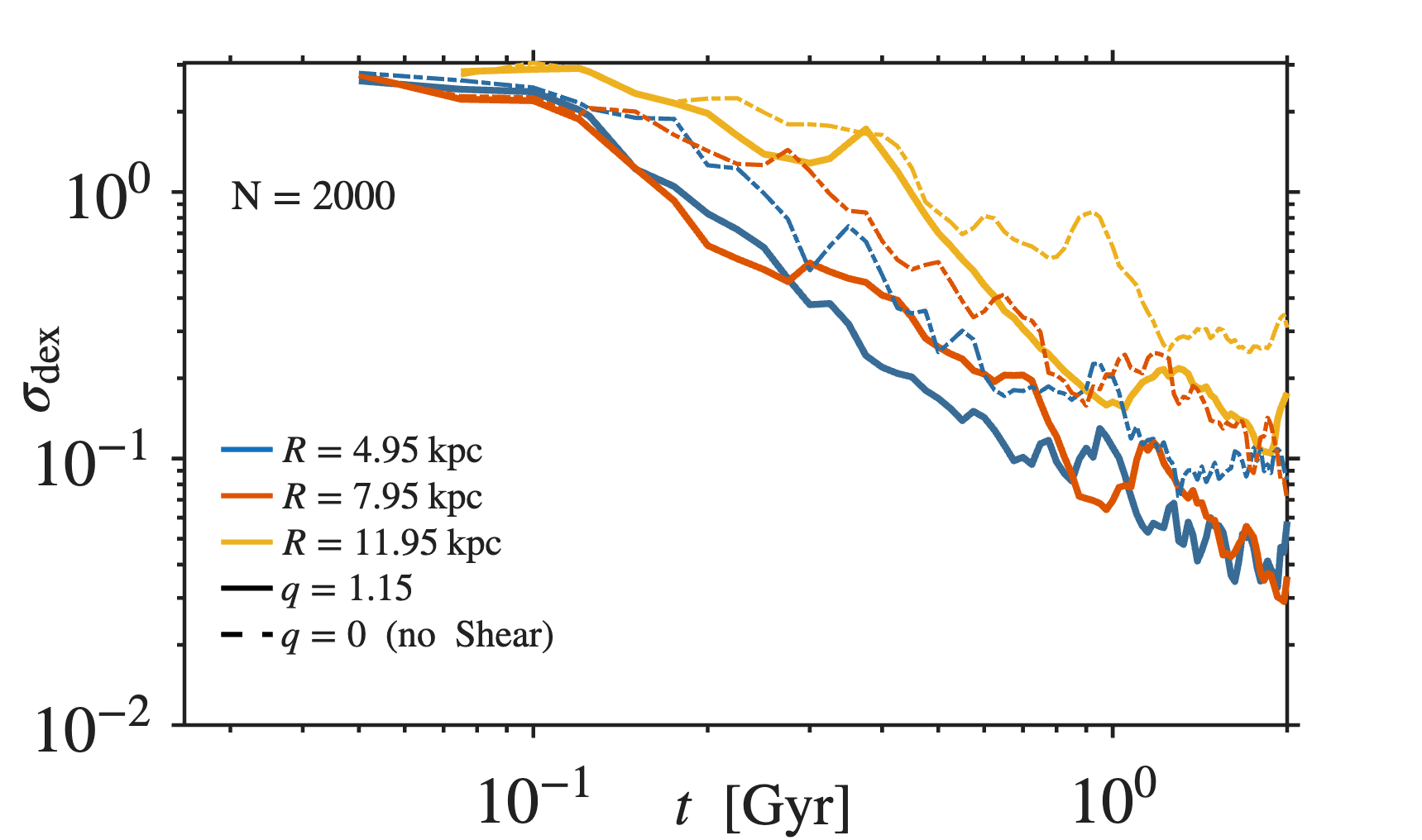}
\caption{Effect of differential rotation on the evolution of the logarithmic $r$-process abundance scatter for two diagnostic source populations with $N_{\rm event} = 500$ and $2000$. All calculations adopt $D = 1~{\rm kpc^2\,Gyr^{-1}}$. Solid curves show the fiducial shear case with $q=1.15$, while dashed curves show the corresponding no-shear case with $q=0$. Colors denote $R\simeq 4.95$, $7.95$, and $11.95~{\rm kpc}$. The same event catalog is used for the $q = 1.15$ and $q = 0$ calculations at each event number. Differential rotation accelerates the reduction of the abundance scatter, with a larger separation between the shear and no-shear calculations for the lower-rate $N_{\rm event} = 500$ model.}
\label{fig:ShearNoShearN50_400}
\end{figure*}
\section{Results}
\label{sec:results}

The stochastic enrichment calculations connect the single-event transport described in Section~\ref{sec:model} to the spatial abundance structure produced by a Galactic population of discrete events. We first establish the source-overlap regimes implied by the transport timescales, then examine the tracer morphology and quantify the temporal and radial evolution of the abundance scatter.

\begin{figure*}
\centering
\includegraphics[width=0.49\linewidth]{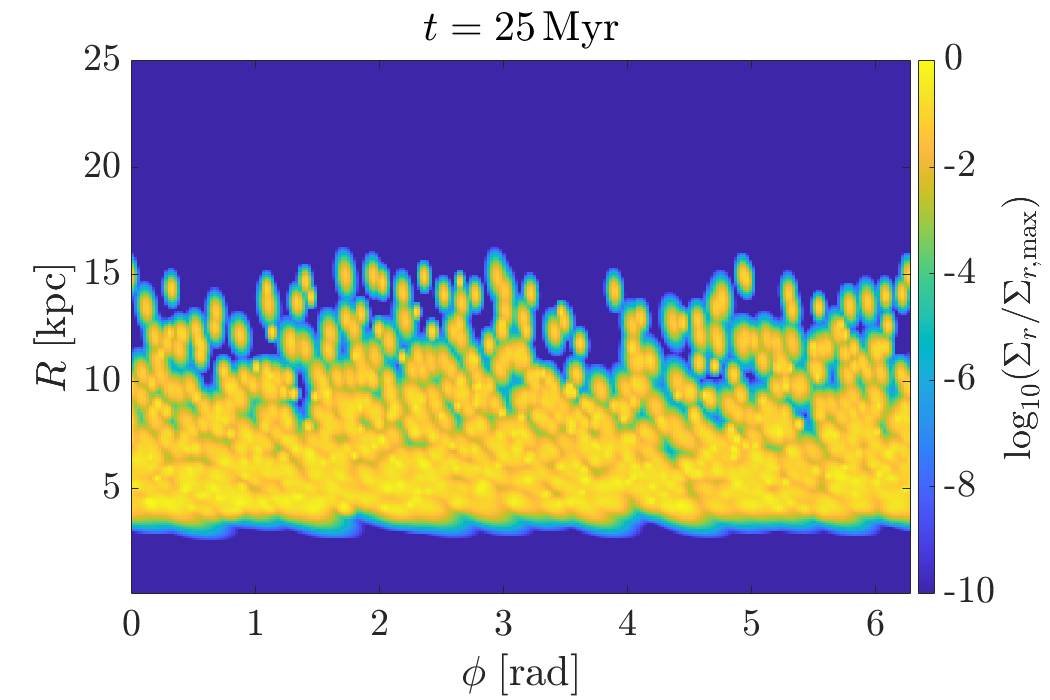}
\includegraphics[width=0.49\linewidth]{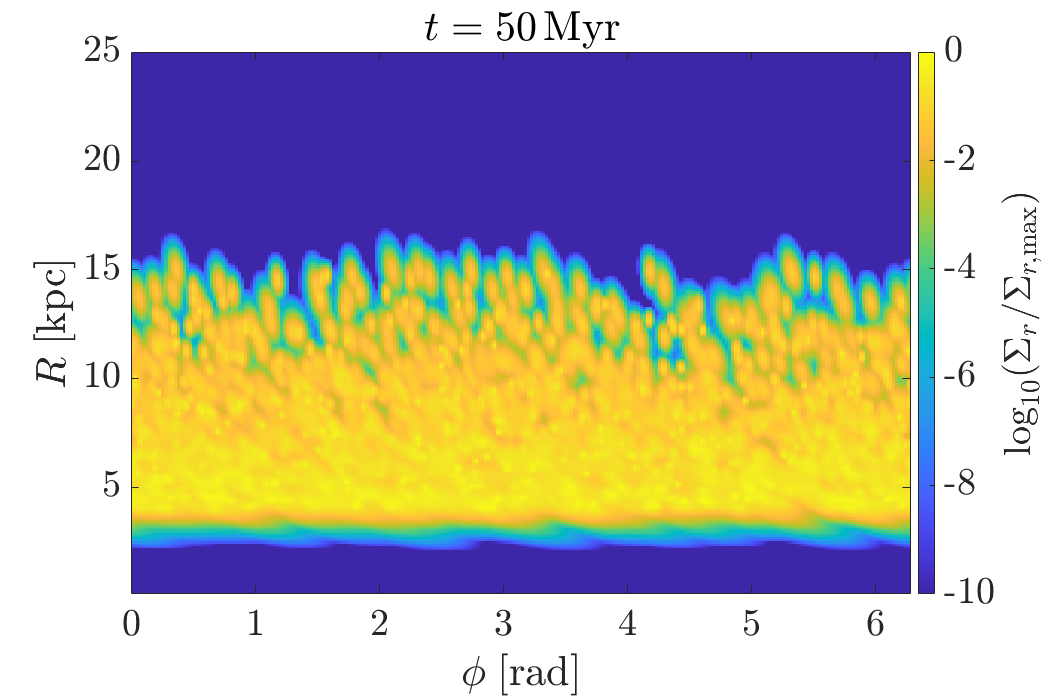}
\includegraphics[width=0.49\linewidth]{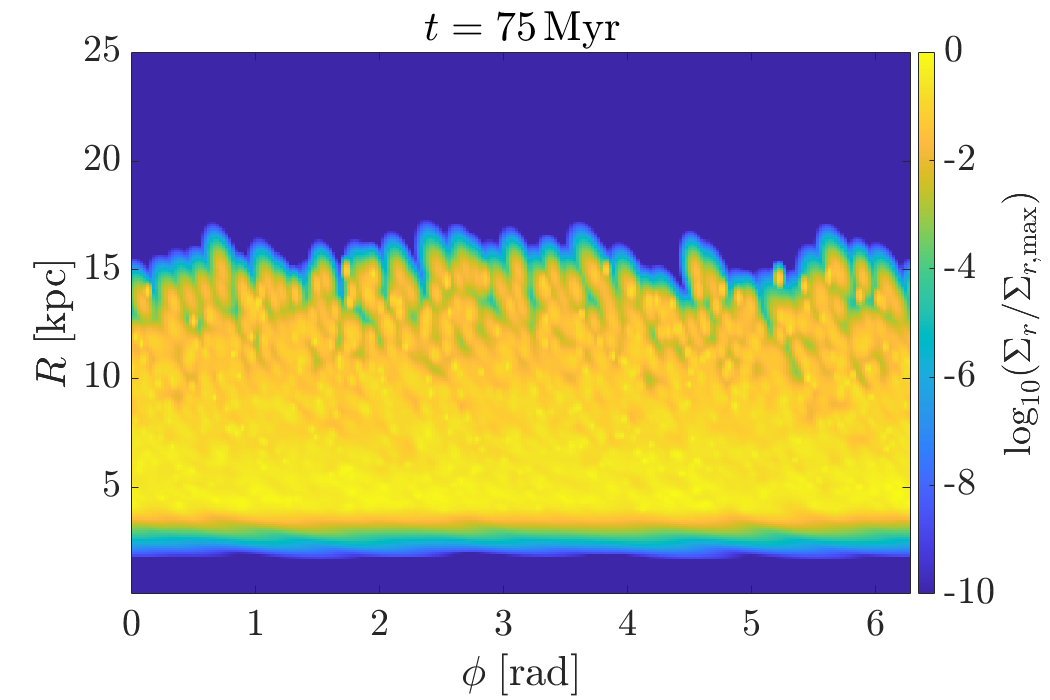}
\includegraphics[width=0.49\linewidth]{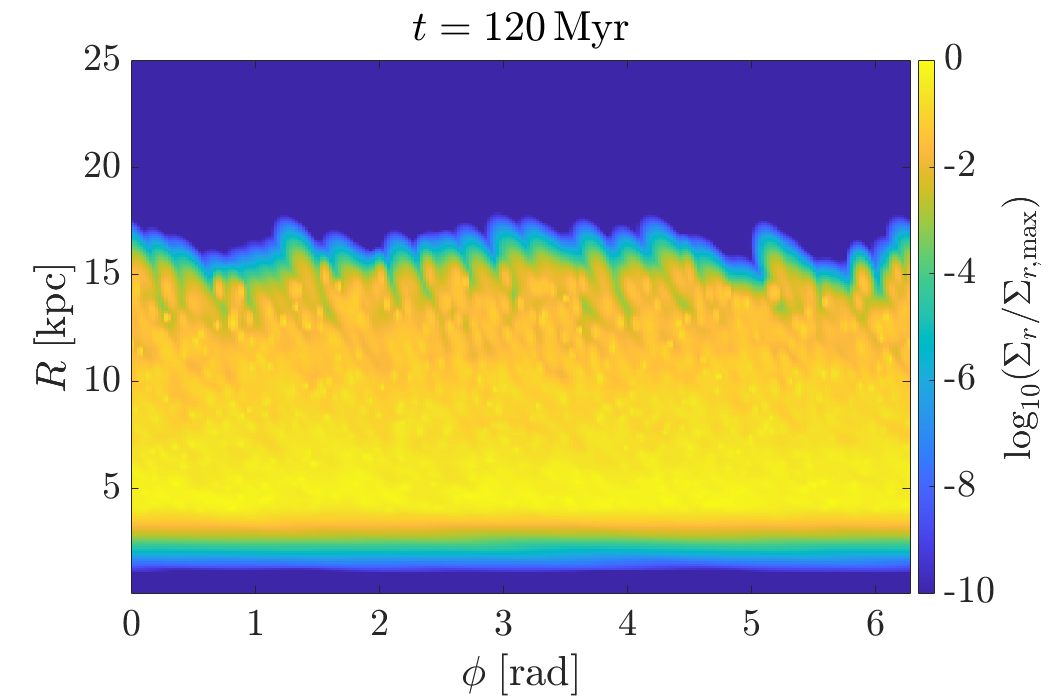}
\caption{Early morphological evolution of the $r$-process surface-density field for the reference high-overlap calculation, $N_{\rm event} = 8\times 10^4$, $D=1.0~{\rm kpc^2\,Gyr^{-1}}$, and $q = 1.15$, at $t = 0.025$, $0.050$, $0.075$, and $0.120~{\rm Gyr}$. Colors show $\log_{10}(\Sigma_r/\Sigma_{r,\max})$, with each epoch normalized to its own maximum. As independent events begin to overlap, the inner disk becomes smoother more rapidly than the outer disk. Dark-shaded radial regions outside $4\leq R/{\rm kpc}\leq 15$ mark domains that are not interpreted quantitatively because they lie outside the adopted source region.}
\label{fig:surface_evolution}
\end{figure*}

\begin{figure*}
\centering
\includegraphics[width=0.98\textwidth]{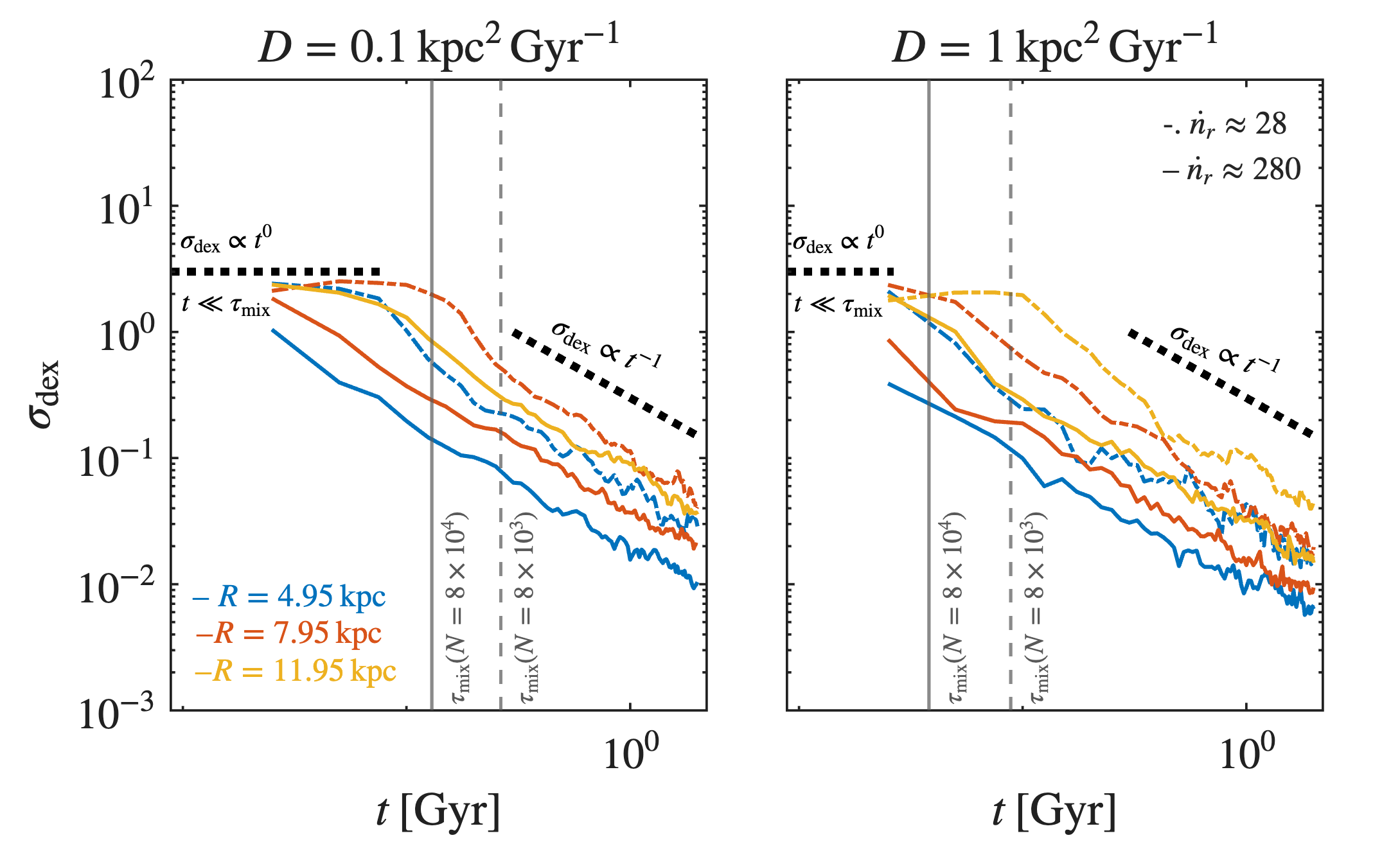}
\caption{Temporal evolution of the central logarithmic $r$-process abundance scatter, $\sigma_{\rm dex} = (P_{84}-P_{16})/2$. The left and right panels show $D=0.1$ and $1.0~{\rm kpc^2\,Gyr^{-1}}$, respectively, at $R\simeq 4.95$, $7.95$, and $11.95~{\rm kpc}$. Dashed and solid curves correspond to $N_{\rm event} = 8\times 10^3 (\dot n_r \approx 28)$ and $8\times 10^4(\dot n_r \approx 280)$, respectively. The vertical dashed and solid grey lines indicate the corresponding characteristic overlap times, $\tau_{\rm mix}$, at $R=8~{\rm kpc}$. The black dots lines illustrate the characteristic scalings $\sigma_{\rm dex}\propto t^0$ and $\sigma_{\rm dex}\propto t^{-1}$ in the limits $t \ll\tau_{\rm mix}$ and $t \gg\tau_{\rm mix}$, respectively. These lines are slope references rather than predictions of the absolute scatter amplitude. The radial ordering, with systematically larger and more persistent scatter at larger Galactocentric radius, reflects the lower local source density and reduced overlap of independent enrichment events in the outer disk.}
\label{fig:scatter_evolution}
\end{figure*}

\begin{figure*}
\centering
\includegraphics[width=0.98\textwidth]{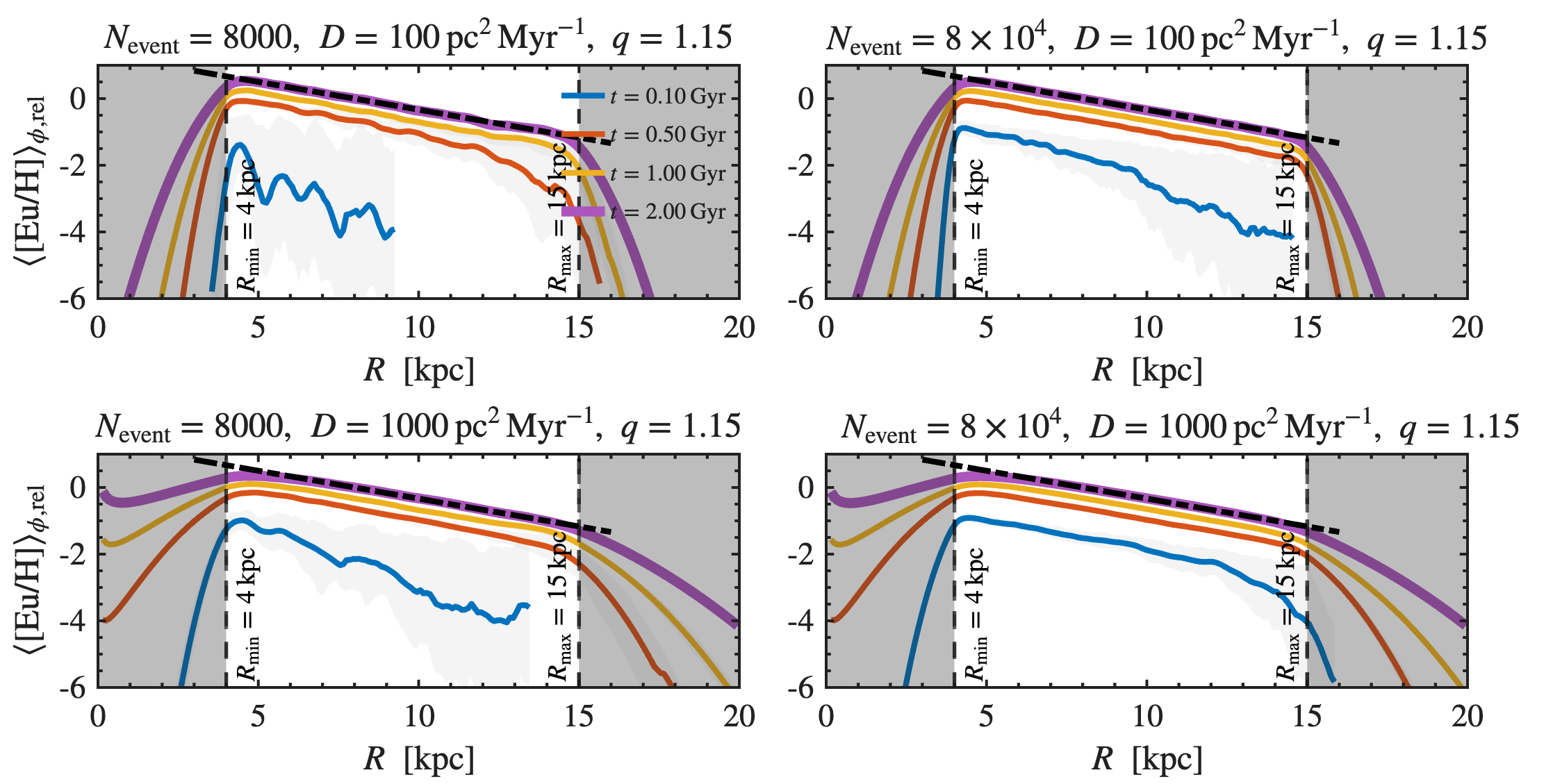}
\caption{Radial evolution of the relative $[\rm{Eu}/\rm{H}]$ tracer proxy. The columns compare $N_{\rm event} = 8\times 10^{3}$ and $8\times 10^{4}$, while the rows show $D=0.1$ and $1.0~{\rm kpc^2\,Gyr^{-1}}$; all calculations adopt $q=1.15$. Colored curves show the azimuthally averaged proxy at $t = 0.1$, $0.5$, $1.0$, and $2.0~{\rm Gyr}$, and shaded regions mark the corresponding 16th--84th percentile range over azimuth. Only radii for which at least 50\% of the azimuthal cells exceed the enrichment threshold $\Sigma_r>10^{-6}\langle\Sigma_r\rangle_\phi,$ are shown. Vertical dashed lines delimit the source region, $4\leq R/{\rm kpc}\leq 15$; material outside this interval therefore arises from transport rather than local injection. The black dashed curves show the analytical exponential source profile, $\log_{10}[\dot n_r(R)/\dot n_r(R_\odot)] =-(R-R_\odot)/(R_d\ln10)$, corresponding to a radial gradient of $-0.167~{\rm dex\,kpc^{-1}}$ for the adopted $R_d = 2.6~{\rm kpc}$. Each model is independently normalized so that its final median proxy at $R_\odot = 8~{\rm kpc}$, using the nearest grid point $R\simeq 7.95~{\rm kpc}$, is zero. Increasing $N_{\rm event}$ suppresses realization-scale radial structure through greater overlap of independent enrichment histories, whereas increasing $D$ broadens the radial redistribution of each event. Because the gas surface density is not evolved, these profiles are relative transport diagnostics rather than predictions of the absolute MW $[\rm{Eu}/\rm{H}]$ gradient.}
\label{fig:EuH_R}
\end{figure*}
\subsection{Source-overlap regimes and shear control}
\label{subsec:overlap_results}

Figure~\ref{fig:Map_ndot_D} shows how the relative importance of shear depends jointly on the turbulent diffusivity and the local event rate. Low $D$ and low $\dot n_r$ produce long source-overlap times, allowing differential rotation to stretch individual enrichment regions before they encounter material from independent events. Increasing either $D$ or $\dot n_r$ shortens $\tau_{\rm mix}$ and moves the system toward diffusion-controlled overlap. The transition follows $\dot n_{r,\rm crit}\propto D^{-3/2}$. For the adopted parameters at $R=8~{\rm kpc}$, the critical rates are approximately $5.0\times10^2$, $97$, and $16~{\rm Gyr^{-1}\,kpc^{-3}}$ for $D=0.1$, $0.3$, and $1~{\rm kpc^2\,Gyr^{-1}}$, respectively.

The matched shear and no-shear calculations in Figure~\ref{fig:ShearNoShearN50_400} provide a direct numerical test of this criterion. For the adopted source distribution, $T_{\rm end} = 2~{\rm Gyr}$, and $h_z=75~{\rm pc}$, the $N_{\rm event}=500$ and $2000$ populations correspond at $R\simeq 7.95~{\rm kpc}$ to local volumetric rates of approximately $\dot n_r\simeq3.5$ and $14.1~{\rm Gyr^{-1}\,kpc^{-3}}$, respectively. For $D=1~{\rm kpc^2\,Gyr^{-1}}$, the corresponding critical rate is $\dot n_{r,\rm crit}\simeq 16~{\rm Gyr^{-1}\,kpc^{-3}}$. Both calculations therefore lie below the crossover, but the $N_{\rm event} = 500$ case lies substantially deeper in the shear-important regime. Consistent with this expectation, the $q = 1.15$ and $q=0$ curves separate much more strongly for $N_{\rm event}= 500$, whereas the separation is reduced for $N_{\rm event} = 2000$ as the source rate moves closer to the critical value. The same event catalog is used in each matched pair, so the difference isolates the effect of differential rotation rather than stochastic variation in the source realization.
\subsection{Morphological evolution}
\label{subsec:morphology_results}

Figure~\ref{fig:surface_evolution} illustrates the early evolution of the projected tracer field for the reference high-overlap calculation. At $t = 25$--$120~{\rm Myr}$, individual injections remain identifiable, while continued enrichment progressively increases the overlap of older structures. The resulting population therefore cannot be characterized by the geometric size of a single enrichment region alone see Figure~\ref{fig:ShearY_Diff_R_Z} corresponding single-event evolution. At sufficiently late times, the azimuthal extent of an individual event becomes comparable to the Galactic circumference, at which point an unwrapped width no longer provides a useful description. 

A radial dependence is already evident at early times. Because the source density decreases outward, independent enrichment regions overlap less frequently at large $R$, while the local shear rate $q\Omega\propto R^{-1}$ also decreases. The inner disk therefore develops smoother azimuthal structure earlier, whereas event-scale fluctuations persist for longer in the outer disk. Figure~\ref{fig:midplane_evolution} shows the later-time midplane morphology. We restrict quantitative interpretation to the modeled source domain, $4\leq R/{\rm kpc}\leq15$.

\subsection{Evolving abundance scatter}
\label{subsec:scatter_results}

Figure~\ref{fig:scatter_evolution} shows the evolution of $\sigma_{\rm dex}$ at representative inner, intermediate, and outer-disk radii for both event-number and diffusivity choices. At fixed $D$ and $R$, the $N_{\rm event}=8\times10^4$ calculation has smaller scatter than the $8\times10^3$ calculation. Increasing $D$ also reduces the scatter, while the abundance fluctuations persist for longer at larger Galactocentric radii. To understand these trends, we distinguish the geometrical overlap of enrichment regions from their individual contributions to the local tracer abundance. Consider a locally homogeneous Poisson population with a constant volumetric event rate $\dot n_r$, each event injecting a tracer mass $M_r$. We first approximate an individual enrichment region by a uniform tracer distribution within a volume $V(\tau)$, where $\tau$ is the time elapsed since injection. The expected number of regions covering a given location at time $t$ is
\begin{equation}
N_{\rm eff}(t) = \dot n_r\int_0^t V(\tau)\,d\tau.
\label{eq:neff_age_integrated}
\end{equation}
For a power-law volume growth, $V(\tau) = C_p\tau^p$, neglecting the initial volume, this gives
\begin{equation}
\begin{split}
N_{\rm eff}(t)&=\frac{\dot n_r C_p}{p+1}t^{p+1} ,
\end{split}
\label{eq:neff_overlap_age}
\end{equation}
The above can be written as $N_{\rm eff}(t)=(p+1)^{-1}\left(t/\tau_{\rm mix}\right)^{p+1}$. where the last equality assumes that the same power-law approximation applies at $\tau_{\rm mix}$. Equation (\ref{eq:swept_volume}) gives $p=3/2$ for three-dimensional diffusion and $p=5/2$ in the shear-dominated limit. At early times, $t\ll\tau_{\rm mix}$, enrichment regions rarely overlap, and an enriched location typically receives material from a single event. The conditional logarithmic percentile width is independent of time in the idealized power-law volume-growth limit, giving $\sigma_{\rm dex}\propto t^0$. For detles of the full derive see Appendix~\ref{app:Campbell theorem}.

At late times, $t\gg\tau_{\rm mix}$, the mean tracer density, $\langle\rho_r\rangle=\dot n_r M_r t$, is independent of the volume growth. The fluctuations, however, receive unequal contributions from events of different ages. Recent events occupy smaller volumes and contribute larger local tracer densities than older events. The usual inverse-square-root dependence on the number of independent contributions therefore cannot generally be applied to the geometrical overlap number.

Thus, when the initial volume is negligible at ages of order $\tau_{mix}$, the local contribution of a characteristic recent event is of order $\delta\rho_r\sim M_r/V(\tau_{mix})$, giving
\begin{equation}
\frac{\delta\rho_r}{\langle\rho_r\rangle}
\sim \frac{1}{\dot n_r tV(\tau_{\rm mix})} =\frac{\tau_{\rm mix}}{p+1}t^{-1}.
\label{eq:scatter_characteristic}
\end{equation}

For a constant injection rate, $\tau_{\rm mix}$ is independent of time, giving a characteristic relative fluctuation that declines as $t^{-1}$. The dependence on turbulent diffusion and differential rotation enters through $\tau_{\rm mix}$, rather than through the temporal exponent. This estimate characterizes the contribution of a recent enrichment event rather than the full variance of the tracer field. The black dotted guides in Figure~\ref{fig:scatter_evolution} illustrate the two characteristic temporal regimes. The early-time flattening is most evident in the lower-rate populations, whereas the well-enriched populations exhibit a declining scatter broadly consistent with a characteristic $t^{-1}$ dependence. These limits describe the qualitative temporal behavior rather than the absolute amplitude of the projected logarithmic scatter.
\subsection{Radial dependence and model domain}
\label{subsec:radial_results}

The radial ordering in Figure~\ref{fig:scatter_evolution} arises primarily from the decline in the local source density, $\dot n_r\propto\exp(-R/R_d)$. At fixed time and for a given projected kernel, Equation~(\ref{eq:projected_age_variance}) gives $\epsilon_{\rm 2D}\propto\dot\Sigma_{\rm ev}^{-1/2}$. The source density alone therefore gives an increase in the relative linear scatter by a factor $\exp[(12-5)~{\rm kpc}/(2R_d)]\simeq3.8$ between $R = 5$ and $12~{\rm kpc}$ for $R_d = 2.6~{\rm kpc}$. Differential rotation introduces an additional radial dependence through the covariance of the individual kernels, since $q\Omega\propto R^{-1}$ for the adopted rotation curve. The above factor is consequently a source-density scaling rather than a quantitative prediction of the logarithmic scatter at every epoch.

Figure~\ref{fig:EuH_R} shows the radial distribution of the relative $[{\rm Eu}/{\rm H}]$ tracer proxy at selected epochs. The proxy is constructed from $\log_{10}\Sigma_r$ and each model is independently normalized so that its final median value at the adopted Solar radius is zero. The azimuthal statistics include only enriched cells, and profiles are shown only where at least $50\%$ of the azimuthal cells satisfy the enrichment criterion  $\Sigma_r>10^{-6}\langle\Sigma_r\rangle_\phi$.

At fixed diffusivity, increasing $N_{\rm event}$ reduces the radial structure at the realization scale and narrows the azimuthal percentile range. Increasing $D$ produces a different change, enlarging the radial extent sampled by each enrichment event. The $D=1.0~{\rm kpc^2\,Gyr^{-1}}$ calculations therefore develop smoother radial structure and redistribute tracer material over a broader radial interval than the corresponding $D = 0.1~{\rm kpc^2\,Gyr^{-1}}$ calculations. At late times, the radial profiles approximately follow the radial dependence of the underlying exponential source distribution within the populated disk, away from its boundaries. The analytic reference follows $\log_{10}[\dot n_r(R,0)/\dot n_r(R_\odot,0)] = -(R-R_\odot)/(R_d\ln 10)$, corresponding to a gradient of $-0.167~{\rm dex\,kpc^{-1}}$. Beyond $R_{\rm max}$, the tracer profile instead reflects redistribution from the populated disk rather than local injection.

The local shearing-sheet approximation becomes progressively less accurate for old enrichment kernels born at small Galactocentric radii, where their radial extent is no longer small compared with the birth radius. Figure~\ref{fig:local_validity} quantifies this through $\epsilon_{\rm loc}=\sigma_R/R_0$ and shows that the approximation remains better controlled near and beyond the Solar radius than in the innermost modeled disk. The finite source-layer thickness also limits the local three-dimensional overlap estimate once the vertical diffusion length exceeds $h_z$, whereas the vertically projected statistic remains two-dimensional. We therefore restrict quantitative radial comparisons primarily to the adopted source domain, $4\leq R/{\rm kpc}\leq15$.

Because the gas surface density is not evolved, the relative profiles in Figure~\ref{fig:EuH_R} are transport diagnostics rather than predictions of the absolute MW $[{\rm Eu}/{\rm H}]$ gradient. A quantitative comparison with the open-cluster gradient discussed by \citet{MoleroM+23} would additionally require the radial gas, star-formation, and iron-enrichment histories.
\section{Discussion and Conclusions}
\label{sec:discussion_conclusions}

The deformation of an individual enrichment region and the chemical homogenization of a stochastic population are physically distinct processes. Differential rotation can strongly modify the geometry of an individual event, but this does not necessarily produce a comparable reduction in the population-level abundance scatter. Chemical homogenization depends not only on the overlap of independently enriched regions, but also on their relative contributions to the local tracer abundance.

The source-overlap calculation makes this distinction quantitative. While we focus on $r$-process enrichment in this work, differential rotation becomes important for geometrical source overlap when the
local enrichment rate is sufficiently low, $\dot n_r\lesssim\dot n_{r,\rm crit}\propto D^{-3/2}$.
Under these conditions, the characteristic overlap time approaches or exceeds $t_c=\sqrt{12}/(q\Omega)$, allowing shear to substantially modify the enrichment geometry before independent enrichment regions overlap. At higher event rates or larger diffusivities, independent enrichment regions overlap before shear appreciably increases the sampled volume. This transition therefore characterizes the relative importance of shear and diffusion for source overlap, rather than a transition between distinct temporal scalings of the abundance scatter.

The temporal evolution of the scatter reflects the unequal contributions of enrichment events of different ages. Recent, compact regions contribute disproportionately to the fluctuations, whereas older regions contribute to the accumulated mean tracer abundance. For a constant injection rate and a finite initial enrichment volume, the absolute density variance approaches a constant when the enrichment volume grows faster than linearly with age, whereas the mean tracer abundance continues to increase linearly. The resulting relative scatter approaches a $t^{-1}$ decline, with a logarithmic correction in the projected diffusion-only limit. The numerical evolution of $\sigma_{\rm dex}$ is consistent with this characteristic temporal behavior. In the idealized three-dimensional limits, the relative linear scatter scales as $N_{\rm eff}^{-2/5}$ and $N_{\rm eff}^{-2/7}$ during diffusion- and shear-dominated evolution, respectively. These scalings differ from the $N_{\rm eff}^{-1/2}$ dependence recovered when varying the event rate at fixed time and transport parameters. Differential rotation therefore modifies the geometrical overlap and fluctuation amplitude without necessarily producing a different asymptotic temporal slope.

The declining source density with Galactocentric radius reduces the number of independent enrichment histories
contributing locally, while the local shear rate also decreases outward. For the adopted disk-like source distribution, the diffusion-limit characteristic overlap time near $12~{\rm kpc}$ is approximately three times longer than near $5~{\rm kpc}$, allowing the outer disk to retain larger fluctuations for longer. Increasing the event number reduces the granularity of the enrichment history, whereas increasing the turbulent diffusivity enlarges the spatial region sampled by each event. Over the parameter range explored here, these effects control the population-level scatter more strongly than differential rotation.

This distinction also determines which observables most directly constrain transport. In the present framework, the width and radial dependence of the local $r$-process abundance distribution are more directly connected to source discreteness and transport efficiency than the mean radial abundance profile. The interpretation of Galactic abundance gradients additionally requires the gas surface-density profile, radial star formation history, chemical enrichment, and stellar migration \citep{SchonrichR_BinneyJ09}. The relative radial tracer profiles in Figure~\ref{fig:EuH_R} are therefore used as transport diagnostics rather than as absolute Galactic abundance predictions. The calculation is deliberately restricted in order to isolate source discreteness, turbulent diffusion, and differential rotation. The event rate is constant over the modeled interval, the source distribution is prescribed, and each event is assigned a fixed tracer yield. The model does not evolve the gas distribution, iron enrichment, stellar migration, or observational selection effects. The analytical variance calculation also assumes local homogeneity, while its connection to the central logarithmic scatter becomes approximate when rare enrichment events dominate the fluctuations. The local shearing-sheet approximation becomes increasingly marginal for old enrichment kernels born in the innermost modeled disk, as quantified in Figure~\ref{fig:local_validity}. Quantitative inference of Galactic transport parameters will ultimately require ensembles of stochastic realizations together with a self consistent chemical-evolution history.

Within these limitations, the calculations establish a clear hierarchy. Turbulent diffusion controls how rapidly each event samples neighboring regions, source discreteness regulates the amplitude and persistence of abundance fluctuations, and differential rotation primarily modifies the morphology and azimuthal extent of the ejecta. The temporal decline of the residual scatter, however, cannot be inferred from the growth of geometrical overlap alone. Galactic $r$-process inhomogeneity therefore reflects the combined dependence of the enrichment history and transport on event rate, diffusivity, shear, and Galactocentric environment, rather than a single global mixing timescale.

\begin{acknowledgments}
The authors thank Barry Ginat, Rosemary Wyse, and James W. Johnson for discussions of disk dynamics and Galactic archaeology. We also thank Kenta Hotokezaka for extremely helpful comments and discussion. YZ acknowledges support from the MAOF grant (no. 12641898), a grant (no. 575/26) from the Israel Science Foundation, and visitor support from the Observatories of the Carnegie Institution for Science, Pasadena, CA, where part of this work was completed. PB's work was funded by a grant (no. 2024788) from the United States-Israel Binational Science Foundation, by a grant (no. 1649/23) from the Israel Science Foundation, and by NASA grant 80NSSC24K0770. 
\end{acknowledgments}

\software{\texttt{AstroColour} \citep{Lane_2025_colour}, \texttt{astropy} \citep{Astropy_2013,Astropy_2018,Astropy_2022}, \texttt{matplotlib} \citep{Hunter_2007}, \texttt{numpy} \citep{Harris_2020}, \texttt{pandas} \citep{McKinney_2010}, \texttt{scipy} \citep{Virtanen_2020}}

\appendix
\restartappendixnumbering
\onecolumngrid

\section{Analytic transport kernel and numerical validation}
\label{app:transport_details}

This Appendix summarizes the exact single-event solution, the treatment of Galactic azimuthal periodicity, the periodic-structure diagnostics, and the numerical and geometrical validity tests used in the main calculation.

\subsection{Single-event Green's function}
\label{app:single_event_kernel}

For constant turbulent diffusivity $D$ and local linear shear $s = q\Omega_0$, an initially isotropic Gaussian enrichment region remains Gaussian but develops an anisotropic covariance tensor. For an event of age $\Delta t$, the nonzero covariance components are
\begin{align}
C_{xx} &= \sigma_0^2+2D\Delta t,\\
C_{xy} &= -s\left(\sigma_0^2\Delta t+D\Delta t^2\right),\\
C_{yy} &= \sigma_0^2+2D\Delta t+s^2\left(\sigma_0^2\Delta t^2+\frac{2}{3}D\Delta t^3\right),\\
C_{zz} &= \sigma_0^2+2D\Delta t.
\label{eq:appendix_covariance}
\end{align}
The off-diagonal term $C_{xy}$ describes the shear-induced tilt of the enrichment region, while the shear-dependent contribution to $C_{yy}$ produces the enhanced azimuthal spreading discussed in Section~\ref{subsec:single_event}. In the absence of shear, the solution reduces to isotropic diffusion.

Writing
\begin{equation}
\boldsymbol{\xi}=(x-\mu_x,y-\mu_y,z-\mu_z)
\end{equation}
for the displacement from the advected cloud center, where $\mu_x=\langle x\rangle$, $\mu_y=\langle y\rangle$, and $\mu_z=\langle z\rangle$ denote the centroid coordinates, the corresponding unwrapped Green's function is
\begin{equation}
G_\infty(\boldsymbol{\xi},\Delta t) =
\frac{\exp\left[-\frac{1}{2}\boldsymbol{\xi}^{\rm T}\mathbf{C}^{-1}\boldsymbol{\xi}\right]}
{(2\pi)^{3/2}\sqrt{\det\mathbf{C}}}.
\label{eq:unwrapped_green}
\end{equation}
The kernel is normalized such that $\int G_\infty\,d^3x=1$ and therefore has dimensions of inverse volume.

At the event birth radius $R_i$, the local azimuthal circumference is $L_y= 2\pi R_i$. Galactic azimuthal periodicity is imposed by summing periodic images,
\begin{equation}
G_{\rm per}(x,y,z,\Delta t) = \sum_{n=-\infty}^{\infty}G_\infty(x,y+nL_y,z,\Delta t).
\label{eq:wrapped_appendix}
\end{equation}
This construction preserves the normalization of the analytic solution and prevents artificial tracer loss through an azimuthal boundary. The periodically wrapped kernel in Equation~(\ref{eq:wrapped_appendix}) is the single-event kernel used in the Galactic superposition calculation.

\subsection{Periodic azimuthal structure of a single event}
\label{app:single_event_mixing}

Once an enrichment region has wrapped significantly around the Galactic ring, an unwrapped linear azimuthal width no longer provides a unique measure of its physical degree of mixing. We therefore characterize the periodic distribution using its azimuthal Fourier amplitudes. For mode $k_m = 2\pi m/L_y$, the normalized Fourier amplitude of the wrapped Gaussian is
\begin{equation}
A_m(t) = \exp\left[ik_m\mu_y(t)-\frac{1}{2}k_m^2C_{yy}(t)\right].
\label{eq:fourier_mode}
\end{equation}
The magnitude of the lowest non-axisymmetric mode is therefore
\begin{equation}
|A_1| = \exp\left[-\frac{1}{2}\left(\frac{2\pi}{L_y}\right)^2 C_{yy}(t)
\right].
\label{eq:A1}
\end{equation}
A localized enrichment region has $|A_1|\simeq 1$, while $|A_1|\rightarrow 0$ as the material approaches an azimuthally uniform ring. The complementary circular variance, $V_{\rm circ} = 1-|A_1|$, therefore increases from zero toward unity. We use $|A_1|$ only as a diagnostic of periodic azimuthal structure and do not identify a chosen Fourier threshold with the physical source-overlap time of a population.

\begin{figure*}
\centering
\includegraphics[width=0.98\textwidth]{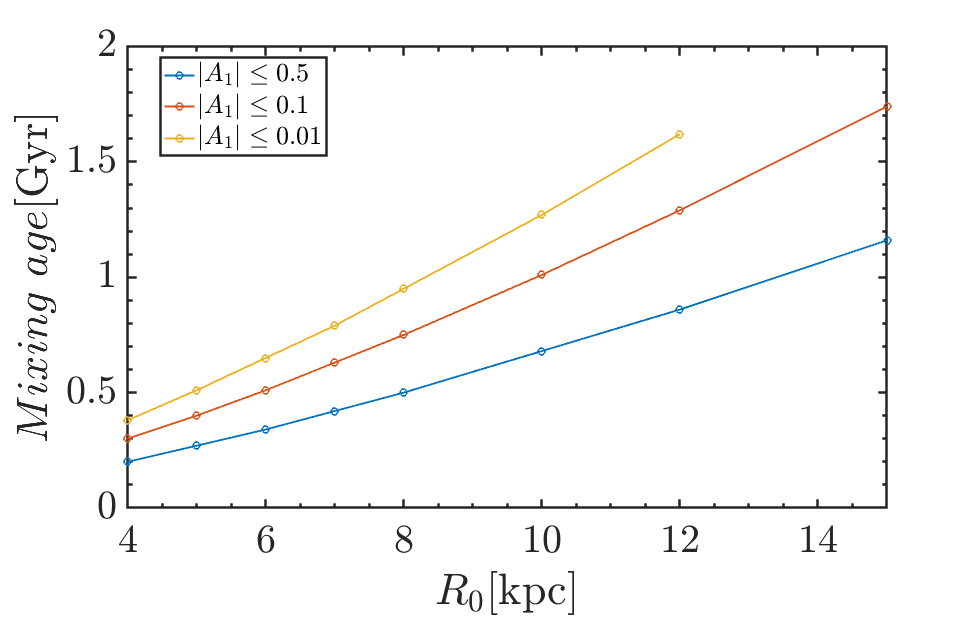}
\caption{Azimuthal-structure decay time of a single enrichment event as a function of Galactocentric birth radius. The curves show the time $t_\phi(A_\star)$ required for the first non-axisymmetric Fourier amplitude to reach $|A_1| = 0.5$, $0.1$, and $0.01$. Non-axisymmetric structure decays more rapidly at small $R_0$ because the local shear is stronger and the circumference of the corresponding Galactic ring is smaller. These times characterize the periodic structure of one event and are not identified with the population source-overlap time.}
\label{fig:azimuthal_mixing}
\end{figure*}

In the late-time shear-dominated regime, $C_{yy}$ gives
\begin{equation}
|A_1| \simeq \exp\left[-\frac{Dq^2v_0^2t^3}{3R_0^4}\right],
\label{eq:A1_asymptotic}
\end{equation}
for the adopted local prescription $\Omega_0 = v_0/R_0$. A specified residual Fourier amplitude $A_\star$ is therefore reached after
\begin{equation}
t_\phi(A_\star) = \left[\frac{3R_0^4\ln(A_\star^{-1})}{Dq^2v_0^2}
\right]^{1/3},
\label{eq:tphi_appendix}
\end{equation}
which has the same $R_0^{4/3}D^{-1/3}q^{-2/3}$ dependence as the single-event wrapping estimate in Equation~(\ref{eq:twrap}). This is a statement about periodic structure of one event, not about population mixing. Figure~\ref{fig:azimuthal_mixing} shows this radius dependence for three residual Fourier-amplitude thresholds.

\begin{figure*}
\centering
\includegraphics[width=0.98\textwidth]{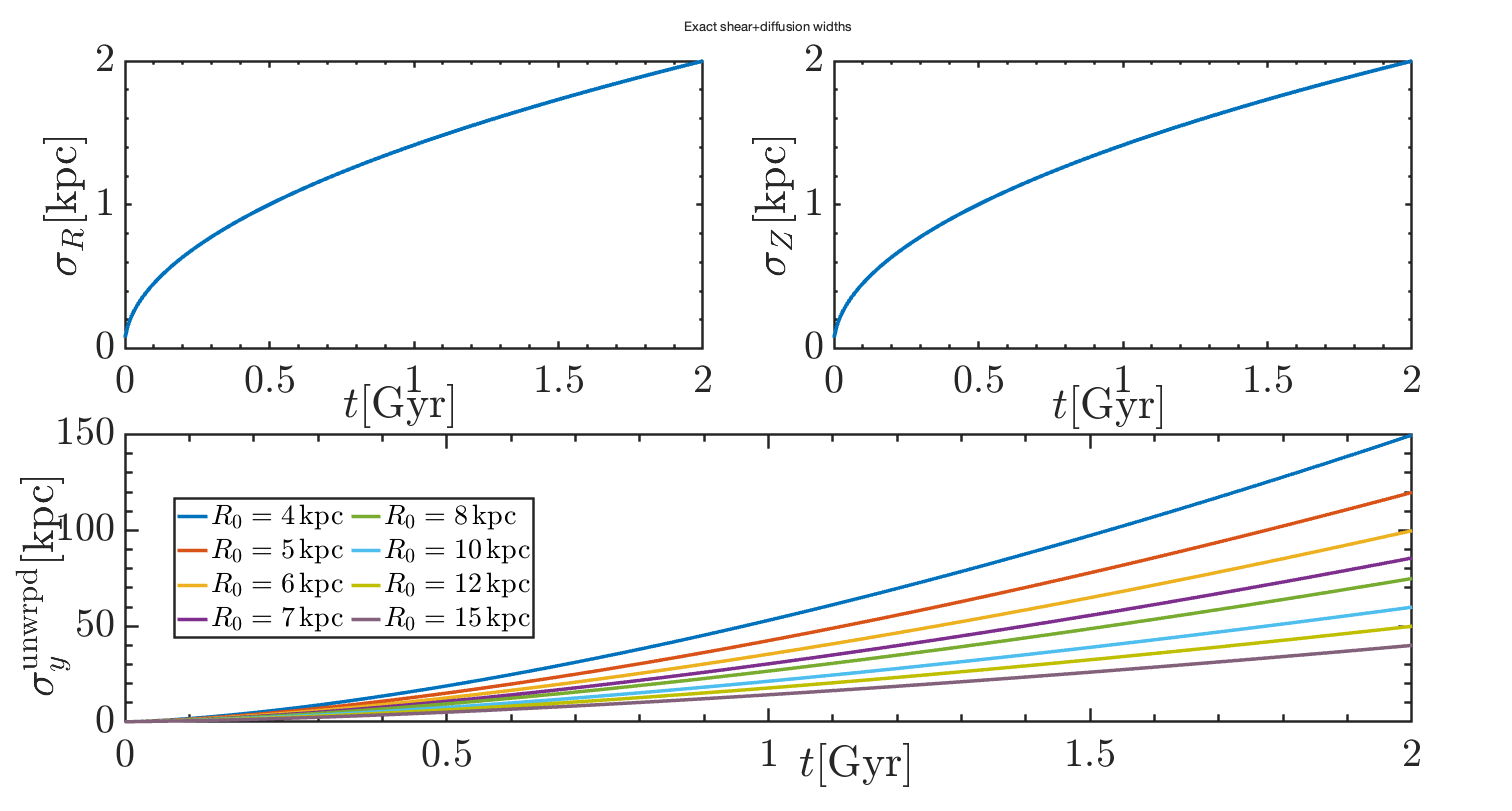}
\caption{Evolution of the single-event kernel widths. The radial and vertical widths are identical for isotropic diffusion and approach the diffusive scaling $\sigma_R = \sigma_z\propto t^{1/2}$ once the initial width becomes unimportant. The unwrapped azimuthal width, $\sigma_y^{\rm unwrapped} = C_{yy}^{1/2}$, grows more rapidly because of the shear-enhanced contribution and approaches $\sigma_y^{\rm unwrapped}\propto t^{3/2}$ in the late-time shear-dominated regime. The azimuthal growth is faster at smaller Galactocentric radius because the local shear rate is larger. Once $\sigma_y^{\rm unwrapped}$ becomes comparable to or exceeds the ring circumference $2\pi R_0$, it should be regarded only as an unwrapped Gaussian width; the periodic Fourier amplitudes provide the appropriate description of the corresponding structure on the Galactic ring.}
\label{fig:ShearY_Diff_R_Z}
\end{figure*}

The individual kernel widths provide a complementary geometric view. The radial and vertical widths are given by Equation~(\ref{eq:sigmaR}) in the main text and are independent of Galactocentric radius for isotropic diffusion. The unwrapped azimuthal width is
\begin{equation}
\sigma_y^{\rm unwrapped} = \sqrt{C_{yy}}.
\end{equation}
Because $C_{yy}$ contains the shear-enhanced term, the azimuthal width grows more rapidly in the inner disk. Once $\sigma_y^{\rm unwrapped}$ becomes comparable to or exceeds $2\pi R_0$, however, it should not be interpreted as the physical linear size of a unique enrichment region on the periodic domain. Figure~\ref{fig:ShearY_Diff_R_Z} shows the corresponding single-event width evolution.

\subsection{Numerical validation and domain of validity}
\label{app:validation}
\label{app:local_validity}

The analytic implementation was tested against direct numerical solutions in the pure-diffusion, pure-shear, and combined shear--diffusion limits. A first-order finite-volume implementation reproduced the radial variance and shear-induced covariance but introduced excess azimuthal variance through numerical diffusion. Open azimuthal boundaries additionally produced late-time tracer loss. Evaluating the exact Gaussian kernel and imposing periodicity through Equation~(\ref{eq:wrapped_appendix}) eliminate both effects without changing the underlying transport physics. Numerical moments measured from the sampled density field agree with the analytic covariance to relative errors of order $10^{-13}$, while mass-quadrature errors are of order $10^{-14}$. The remaining differences are therefore at the level of floating-point precision.

The principal physical approximation is geometrical. The local shearing-sheet treatment assumes that the radial extent of an individual enrichment region remains small compared with its birth radius. We characterize this using
\begin{equation}
\epsilon_{\rm loc}(t;R_0) = \frac{\sigma_R(t)}{R_0},
\label{eq:epsilon_local}
\end{equation}
where $\sigma_R(t)$ is given by Equation~(\ref{eq:sigmaR}).

For the fiducial $D=1.0\,{\rm kpc^2\,Gyr^{-1}}$ calculation, $\sigma_R\simeq2\,{\rm kpc}$ after $2\,{\rm Gyr}$. Consequently,
\begin{equation}
\epsilon_{\rm loc}\simeq
\begin{cases}
0.50, & R_0=4~{\rm kpc},\\
0.40, & R_0=5~{\rm kpc},\\
0.33, & R_0=6~{\rm kpc},\\
0.29, & R_0=7~{\rm kpc},\\
0.25, & R_0=8~{\rm kpc},\\
0.20, & R_0=10~{\rm kpc},\\
0.17, & R_0=12~{\rm kpc},\\
0.13, & R_0=15~{\rm kpc}.
\end{cases}
\end{equation}
Old enrichment kernels originating at $R_0 \lesssim 5\,{\rm kpc}$ therefore become marginal applications of the local approximation, while those born near and beyond the Solar radius remain substantially better localized. The reference values $\epsilon_{\rm loc}=0.25$ and $0.40$ are diagnostic guides rather than formal mathematical boundaries. Azimuthal wrapping does not itself violate the shearing-sheet approximation; the relevant expansion parameter is the radial cloud width relative to its birth radius.

\begin{figure*}
\centering
\includegraphics[width=0.98\textwidth]{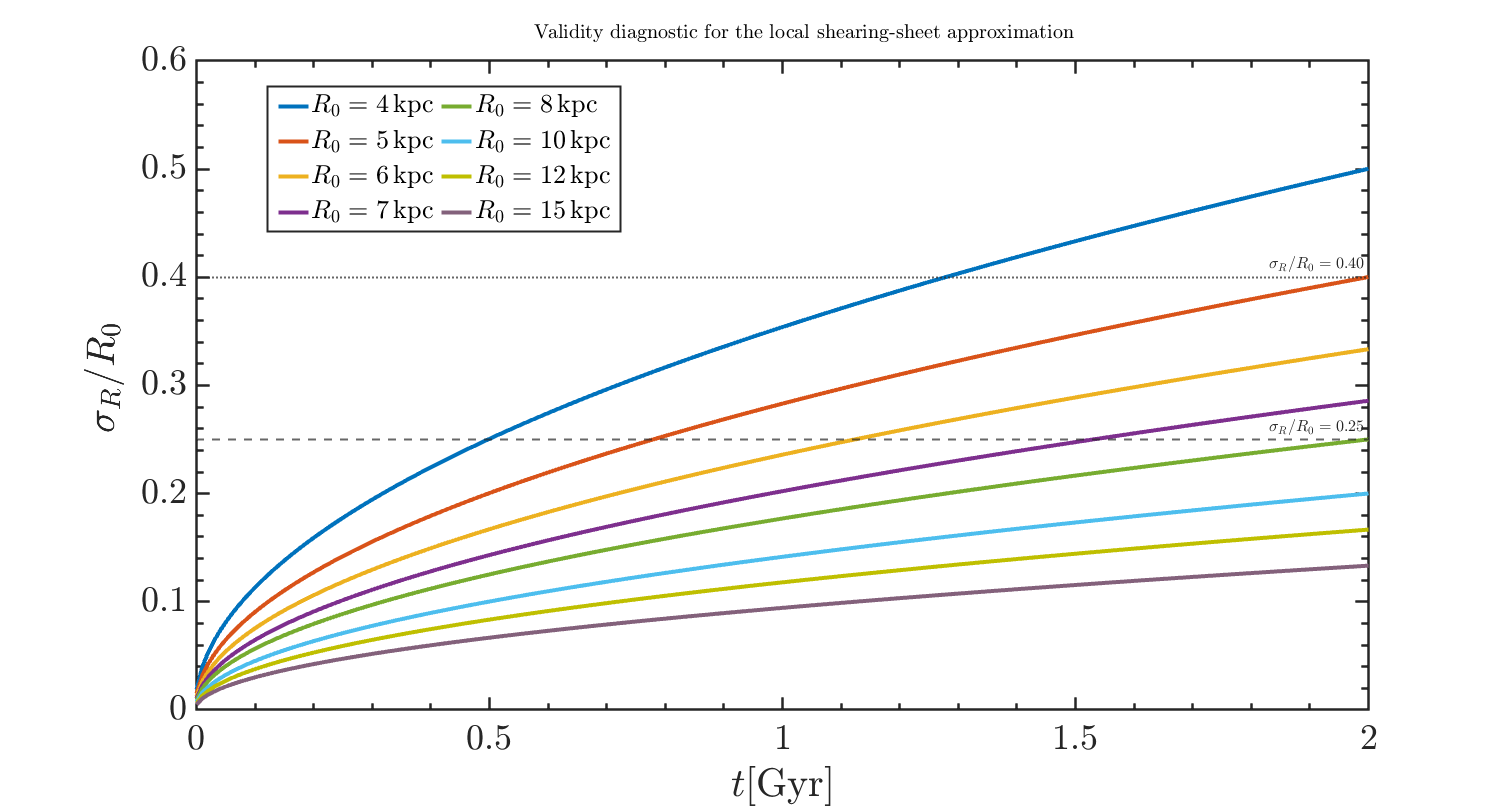}
\caption{Validity diagnostic for the local shearing-sheet approximation. The curves show $\epsilon_{\rm loc} = \sigma_R/R_0$ for enrichment events born at the reference radii. The horizontal levels at $0.25$ and $0.4$ indicate increasingly marginal use of the local approximation and are intended only as diagnostic guides. The approximation remains most reliable for young events and at large Galactocentric radius.}
\label{fig:local_validity}
\end{figure*}

Figure~\ref{fig:local_validity} shows the time dependence of this diagnostic over the modeled radial range.

\subsection{Supplementary morphology and radial transport diagnostics}
\label{app:supplementary}

\begin{figure*}
\centering
\includegraphics[width=0.49\linewidth]{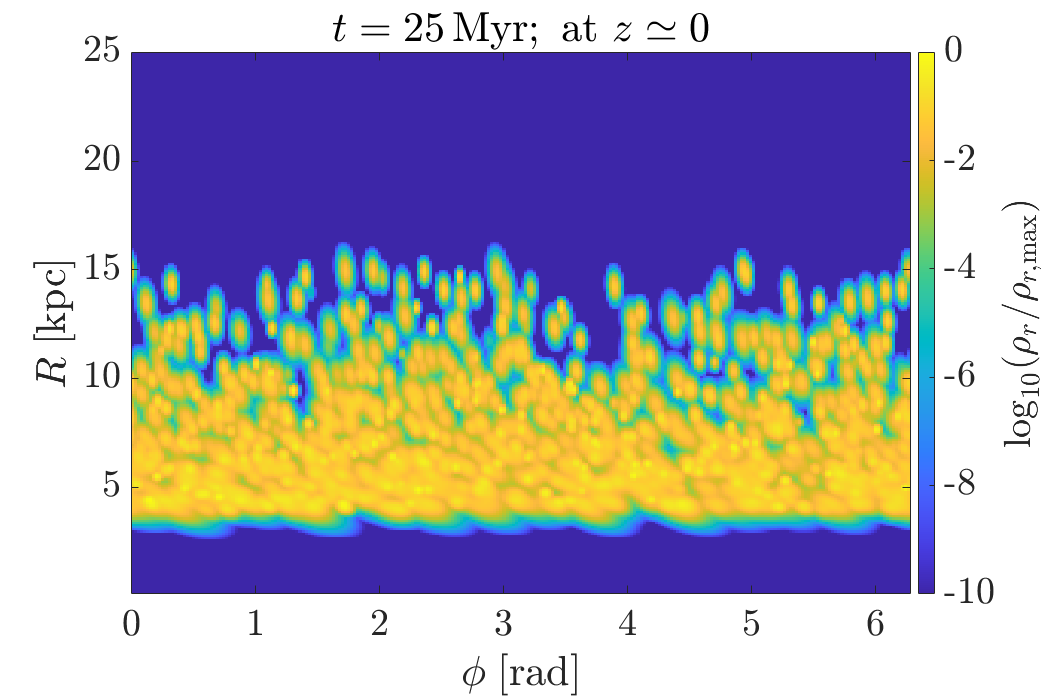}
\includegraphics[width=0.49\linewidth]{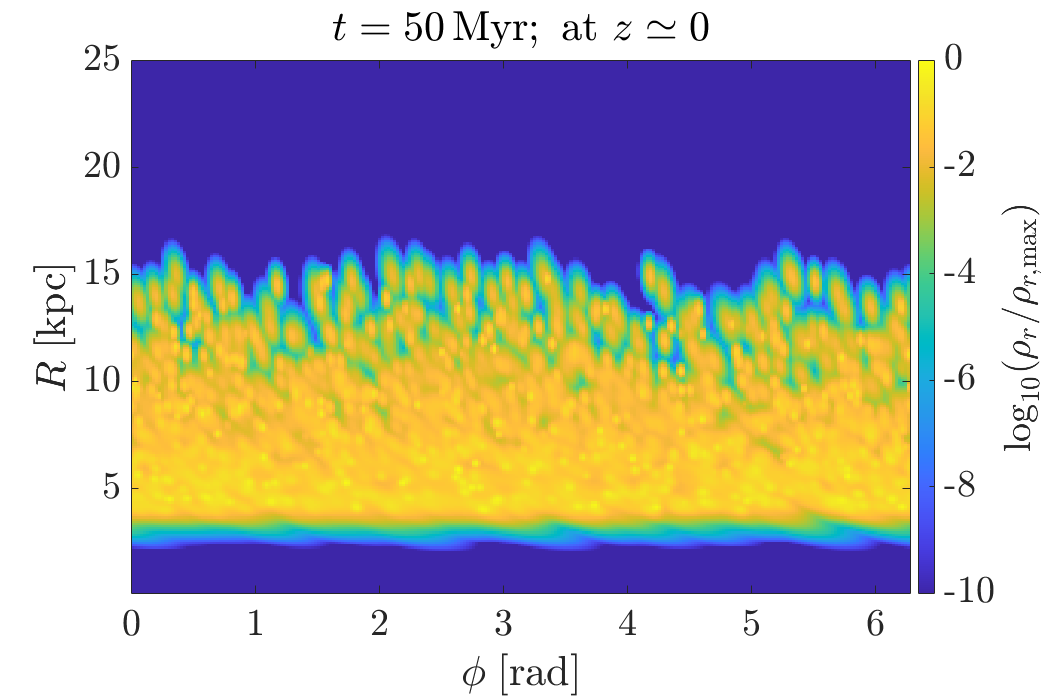}
\includegraphics[width=0.49\linewidth]{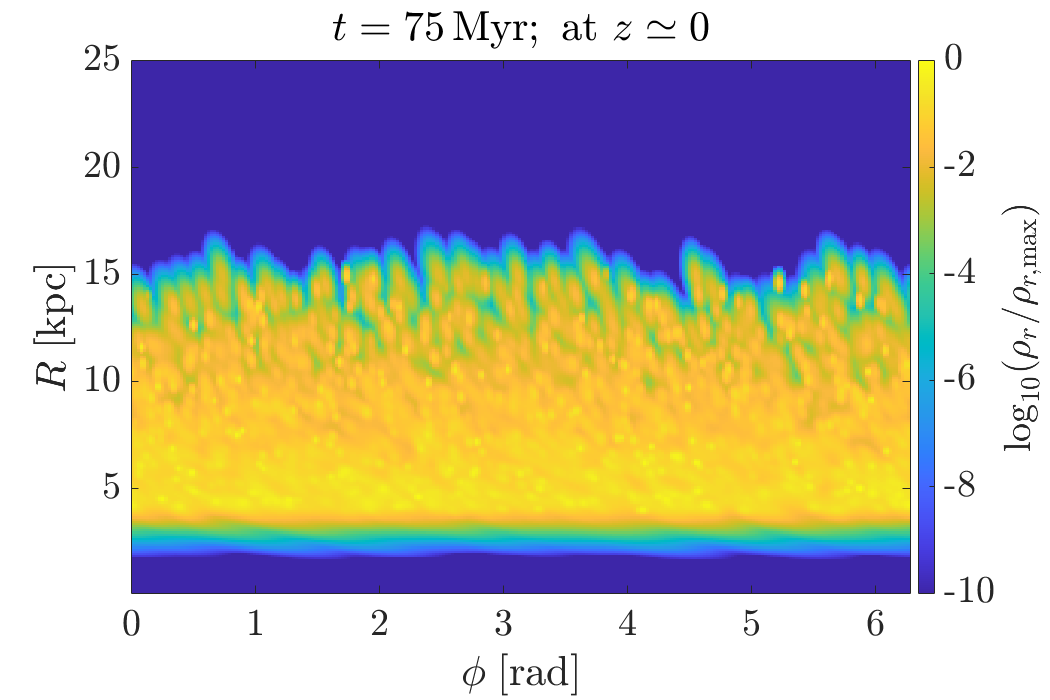}
\includegraphics[width=0.49\linewidth]{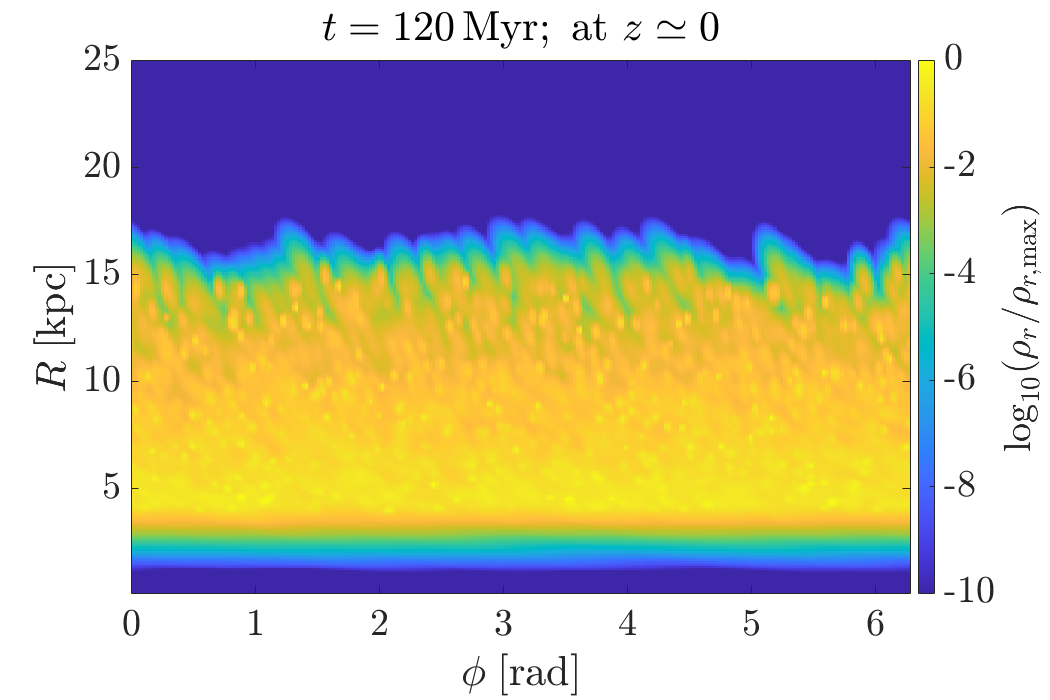}
\includegraphics[width=0.49\linewidth]{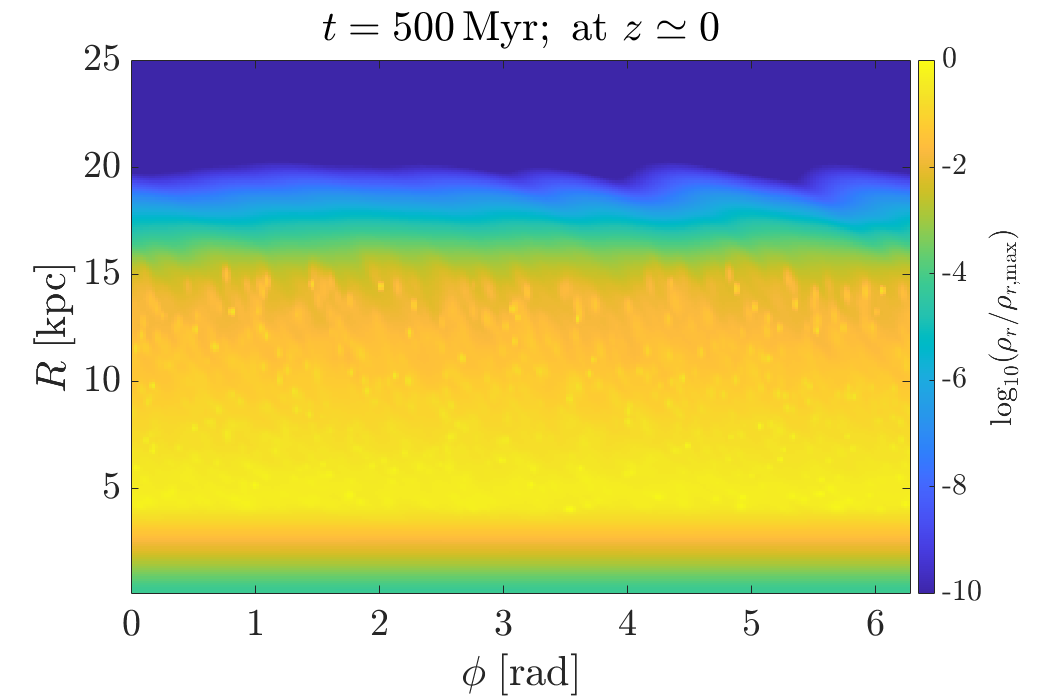}
\includegraphics[width=0.49\linewidth]{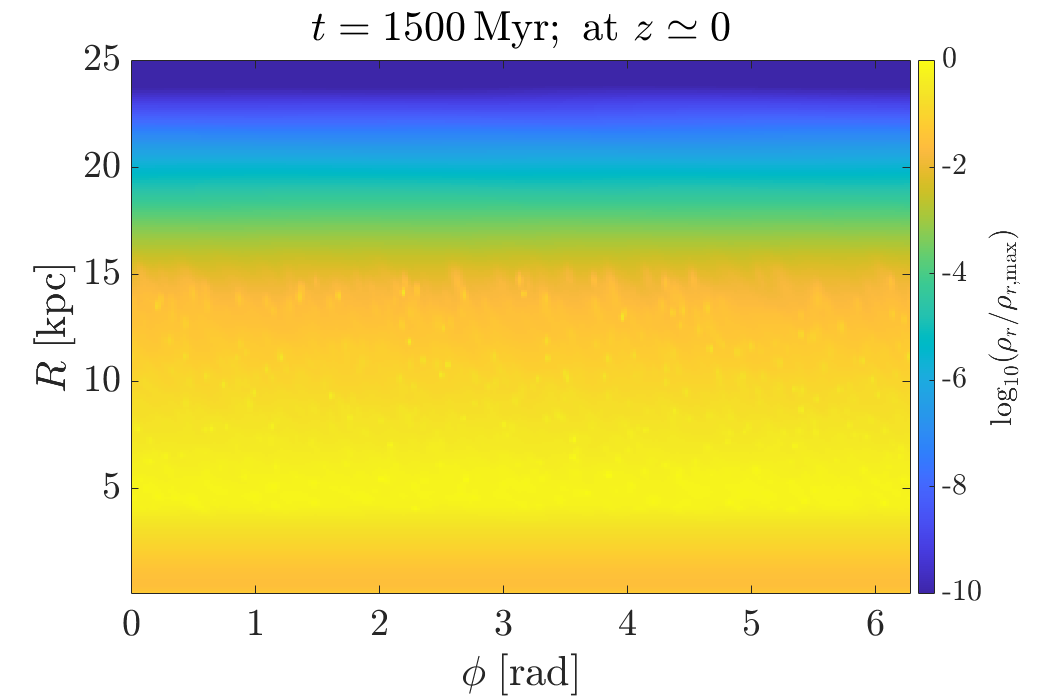}
\includegraphics[width=0.49\linewidth]{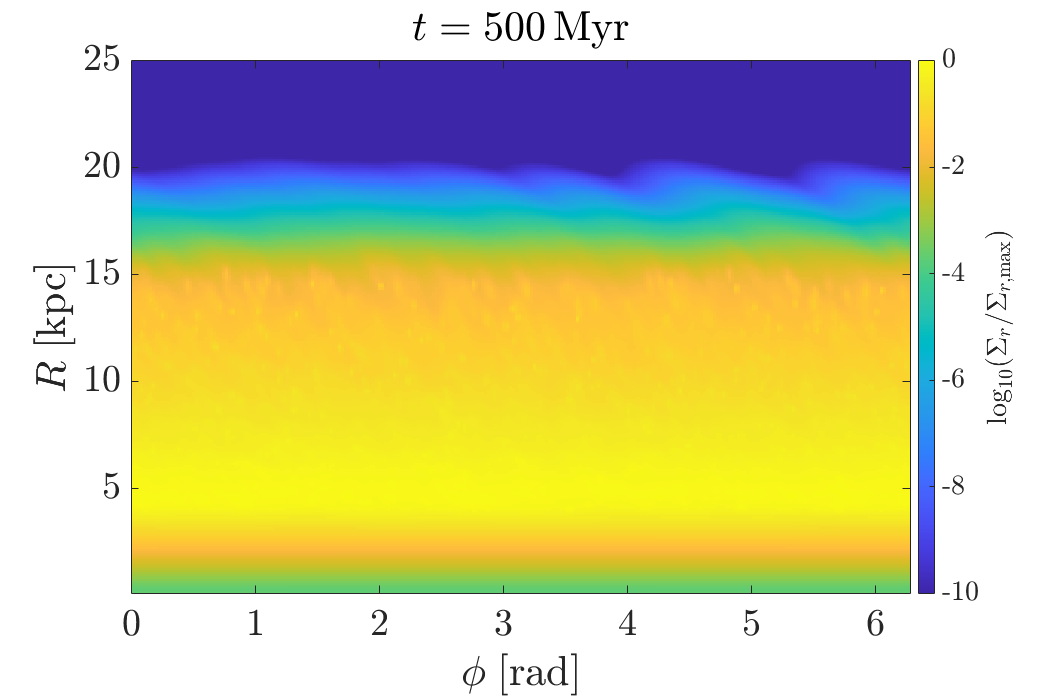}
\includegraphics[width=0.49\linewidth]{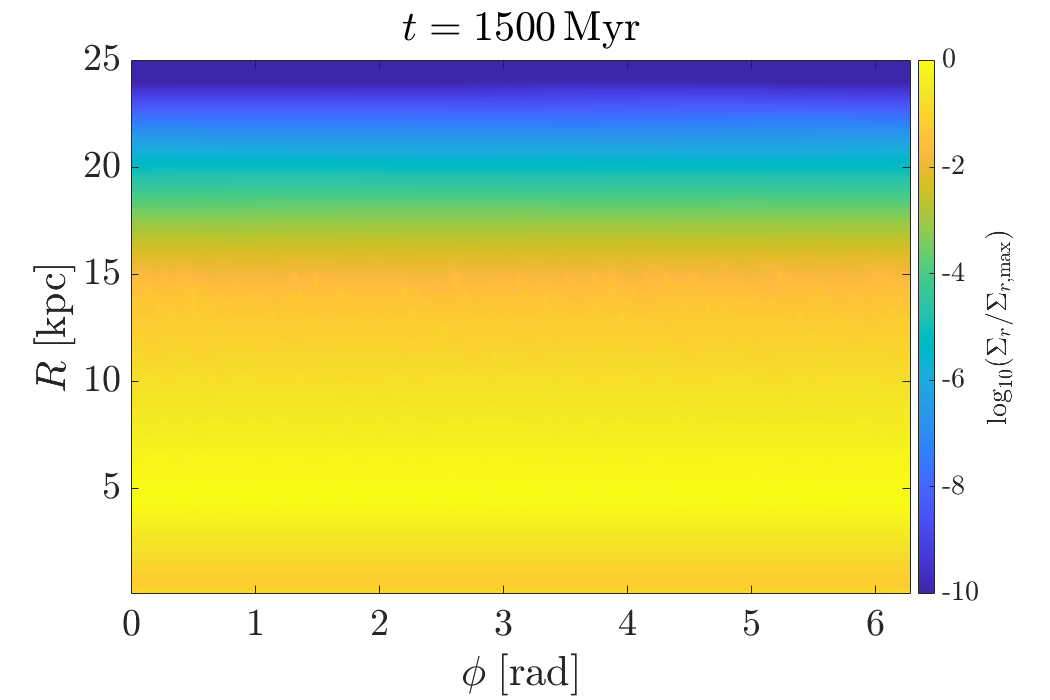}
\caption{Midplane counterpart of Figure~\ref{fig:surface_evolution}. The first six panels show the evolution of the $r$-process density at $z\simeq 0$ for the reference high-overlap calculation, $N_{\rm event}=8\times 10^4$, $D=1.0\,{\rm kpc^2\,Gyr^{-1}}$, and $q=1.15$, at $t=0.025$, $0.050$, $0.075$, $0.120$, $0.5$, and $1.5\,{\rm Gyr}$. Colors show $\log_{10}(\rho_r/\rho_{r,\max})$, with each epoch normalized to its own maximum. The bottom row shows the corresponding projected surface density at $t=0.5$ and $1.5\,{\rm Gyr}$.}
\label{fig:midplane_evolution}
\end{figure*}

The main analysis is based primarily on the projected tracer surface density. Figure~\ref{fig:midplane_evolution} shows the corresponding density in the Galactic midplane. The close similarity between the midplane and projected morphology demonstrates that vertical integration preserves the dominant planar enrichment structures in the present model.

\section{The Poisson enrichment field --Campbell theorem}
\label{app:Campbell theorem}

More generally, the relative linear variance of the local Poisson population is obtained by summing the contributions of events of different ages,
\begin{equation}
\epsilon^2(t)\equiv
\frac{\operatorname{Var}(\rho_r)}{\langle\rho_r\rangle^2} =\frac{1}{\dot n_r t^2}\int_0^t\frac{d\tau}{V(\tau)}.
\label{eq:age_integrated_variance}
\end{equation}

A finite initial enrichment volume regularizes the contribution of arbitrarily young events. For $V(\tau)\propto\tau^p$ at large ages and $p>1$, the integral converges, so the absolute density variance approaches a constant, whereas the mean density continues to increase linearly.

Combining Equations~(\ref{eq:neff_age_integrated}) and (\ref{eq:age_integrated_variance}) gives
\begin{equation}
\epsilon^2N_{\rm eff} = \frac{1}{t^2}\left[\int_0^t V(\tau)\,d\tau\right]
\left[\int_0^t\frac{d\tau}{V(\tau)}\right]
\geq1,
\label{eq:overlap_variance_relation}
\end{equation}
where the inequality follows from the Cauchy--Schwarz inequality. Equality holds when the enrichment volume is independent of age. Thus, the approximation $\epsilon^2=N_{\rm eff}^{-1}$ generally underestimates the relative linear variance of a continuously injected population. At fixed event rate and transport parameters, the resulting late-time scaling is
\begin{equation}
\epsilon\propto t^{-1}\propto N_{\rm eff}^{-1/(p+1)}.
\label{eq:sigma_scaling}
\end{equation}

For the idealized three-dimensional diffusion and shear-enhanced limits, this gives $\epsilon\propto N_{\rm eff}^{-2/5}$ and $N_{\rm eff}^{-2/7}$, respectively. Both have the same asymptotic temporal slope, although their fluctuation amplitudes differ. In contrast, at fixed time and fixed volume-growth law,
Equation~(\ref{eq:age_integrated_variance}) gives $\epsilon\propto\dot n_r^{-1/2}\propto N_{\rm eff}^{-1/2}$.
The dependence on the geometrical overlap number therefore differs between increasing the event rate and following the temporal evolution of a given population.

In the opposite limit, $N_{\rm eff}\ll1$, the enriched fraction is $1-\exp(-N_{\rm eff})\simeq N_{\rm eff}$, and an enriched location is typically sampled by a single event. For negligible initial volume, the normalized age $a =\tau/t$ of this event follows the conditional distribution $f(a)=(p+1)a^p$. The logarithmic density
varies as $-p\log_{10}a$ apart from a time-dependent additive constant, giving a time-independent conditional percentile width,
\begin{equation}
\sigma_{\rm dex,1}= \frac{p}{2(p+1)}\log_{10}\left(\frac{0.84}{0.16}\right).
\label{eq:scatter_single_event}
\end{equation}

This limit applies to uniform enrichment regions and conditioning on enriched locations. For Gaussian kernels, the early-time scatter also depends on the initial width and the selection of enriched cells.

The statistic in Figure~\ref{fig:scatter_evolution} is measured from the vertically projected tracer field rather than the three-dimensional density. For the adopted vertical source distribution, the local surface event rate is $\dot\Sigma_{\rm ev}(R)=2h_z\dot n_r(R,0)$. The effective area of a normalized projected Gaussian kernel is $A_{\rm eff}(\tau)=4\pi\sqrt{\det \bf{C}_{\rm 2D}(\tau)}$,
where $\bf{C}_{\rm 2D}$ is the in-plane covariance matrix. In the locally homogeneous Poisson limit, integrating the squared kernel over the source population gives \citep[e.g.,][]{KrumholzM_TingYuan_Sen18}
\begin{equation}
\epsilon_{\rm 2D}^2\equiv
\frac{\operatorname{Var}(\Sigma_r)}{\langle\Sigma_r\rangle^2}
=\frac{1}{\dot\Sigma_{\rm ev}t^2}
\int_0^t\frac{d\tau}{A_{\rm eff}(\tau)}.
\label{eq:projected_age_variance}
\end{equation}
At ages for which the initial kernel width is negligible, $A_{\rm eff}(\tau)\simeq8\pi D\tau[1+(\tau/t_c)^2]^{1/2}$.

The projected footprint therefore grows linearly with age for pure diffusion and quadratically at late ages for nonzero shear. For pure diffusion with initial Gaussian width $\sigma_0$, the variance integral is proportional to $\ln(1+t/\tau_b)$, where $\tau_b=\sigma_0^2/(2D)$. For nonzero shear, the integral instead converges at large ages. The asymptotic relative linear scatter is thus
\begin{equation}
\epsilon_{\rm 2D}\propto
\begin{cases}
t^{-1}[\ln(t/\tau_b)]^{1/2}, & q=0,\\
t^{-1}, & q\ne0,\quad t\gg t_c,
\end{cases}
\label{eq:projected_scatter_scaling}
\end{equation}
where the late-time limits also require $t\gg\tau_b$. The logarithmic percentile width is not generally determined by the linear variance alone. When the relative fluctuations are small and the central abundance distribution is approximately Gaussian, $\sigma_{\rm dex}\simeq\epsilon_{\rm 2D}/\ln 10$. These asymptotic scalings apply to the locally homogeneous, unwrapped transport model. The above expressions therefore provide characteristic temporal scalings rather than exact asymptotic predictions for the full Galactic calculation. For comparison, applying the equal-contribution approximation $\epsilon\propto N_{\rm eff}^{-1/2}$ to $N_{\rm eff}\propto t^{p+1}$ would give $\epsilon\propto t^{-(p+1)/2}$. This corresponds to $t^{-5/4}$ and $t^{-7/4}$ in the three-dimensional diffusion- and shear-dominated limits, respectively. Both predict a steeper temporal decline than the age-integrated variance calculation developed above.

\bibliography{RprocessRef2026}
\bibliographystyle{aasjournalv7}

\end{document}